\documentclass[pdflatex,sn-basic]{sn-jnl}
\usepackage{graphicx}
\usepackage{multirow}
\usepackage{amsmath,amssymb,amsfonts}
\usepackage{booktabs}
\usepackage{algorithm}
\usepackage{listings}
\usepackage{algpseudocode}
\graphicspath{{figs/}}
\usepackage{xcolor}
\definecolor{OIblue}{HTML}{0072B2}\definecolor{OIamber}{HTML}{E69F00}\definecolor{OIgreen}{HTML}{009E73}
\usepackage{tikz}
\usetikzlibrary{arrows.meta,positioning,shapes.geometric,fit}
\usepackage{pgfplots}
\pgfplotsset{compat=1.17}
\usepackage{url}
\usepackage{rotating}

\newcommand{\taub}{$\tau$-bench}
\hypersetup{pdftitle={When Should the Judge Be Asked? Gating LLM Judges in Rule-Based Root-Cause Attribution for Agent Failures},pdfauthor={Naveen Babu Narayanan Nair, Navanith Naveen Babu Nair},pdfkeywords={AI agents, multi-agent systems, failure attribution, LLM-as-a-judge, trustworthy LLMs, runtime monitoring}}
\begin{document}

\title[When Should the Judge Be Asked?]{When Should the Judge Be Asked? Gating LLM Judges in Rule-Based Root-Cause Attribution for Agent Failures}

\author*[1]{\fnm{Naveen Babu} \sur{Narayanan Nair}}\email{naveenbabunarayanannair@gmail.com}

\author[1]{\fnm{Navanith Naveen Babu} \sur{Nair}}\email{navanithnaveennair@gmail.com}

\affil*[1]{\orgname{Independent researcher}}

\abstract{When an AI agent fails, developers need the step that caused the failure, not where it became visible.
Debugging tools pair cheap rules with a costly large language model (LLM) judge, but when to trust the judge is usually an untested constant.
This is a cost-and-trust study, not a new method. Holding engine and judge fixed, we compare nine policies for when to consult the judge, using Tracedown, our open-source debugger, on 184 failed Who\&When runs, 499 \taub{} runs and 106 TraceElephant runs.
Asking the judge only when the rules are unsure (66 of 126 algorithm-generated runs) doubles exact step accuracy on algorithm-generated runs, from 21.4\% to 42.9\%, at 0.52 calls per run, but lifts hand-crafted runs only from 19.0\% to 24.1\%.
Asking every time adds 2.4 to 4.0 points for 1.9 times the calls (not significant after correction).
Top-three restriction lowers accuracy; voting adds under one point.
On \taub{} the rules alone reach 73.6\% and the judge never exceeds them (68.9\% to 73.1\%, five runs).
The judge's help sits in short logs and at one rule score (0.50); the two overlap, so we cannot say which matters (exploratory).
On TraceElephant the gate lifts step accuracy from 8.5\% to 24.9\% (+16.4 points), but not measurably on SWE-Agent (44 runs).
Builders should test a gate on labeled failures first: it may track log length, not the rule score.
Results rest on one engine we wrote, mechanical \taub{} labels (50 checked by one author), one main judge family and exploratory analyses.}


\maketitle

\section{Introduction}
An agent that books a meeting may fail at step~5, when the calendar tool rejects a date, although the mistake happened at step~4, when the model wrote ``Friday'' where an ISO date was required.
The warning light is not the broken part.
Debugging an agent therefore means \emph{failure attribution}: naming the agent and the step whose mistake decided the failure \citep{zhang2025whowhen}.

Two families of methods exist.
\emph{Large language model (LLM) judges} read the run and name the step \citep{zhang2025whowhen,zheng2023judge}.
On the Who\&When benchmark, the best GPT-4o judge found the exact step in 16.6\% of algorithm-generated runs and 8.8\% of hand-crafted runs when the correct final answer was hidden \citep{zhang2025whowhen}.
Multi-turn judge agents do better at a higher token cost \citep{zhu2026agentdebugx}.
\emph{Rule-based analysis} reads tool errors, loops, retrieval results and data flow, in the spirit of program fault localization \citep{wong2016survey}.
It is free and deterministic but cannot tell that an agent refunded the wrong order.

Practical tools combine the two.
To study this decision we need an engine whose rules we can inspect and rerun.
We use Tracedown, an open-source rule-based debugger that we wrote, as the reference implementation.
It runs eleven rule detectors on every failed run and asks a judge only when its best finding is weak.
AgentDebugX escalates ambiguous cases to a multi-turn investigator \citep{zhu2026agentdebugx}.
The escalation rule decides both cost and accuracy, yet it is usually a fixed constant.
A useful analogy is a junior doctor who sees every patient and calls a specialist only when unsure: the hospital's results depend on when that call is made, not only on how good the specialist is.

This is a question about trustworthy use of LLMs in software engineering, in the two directions of this special issue.
Tool-using and multi-agent systems fail in ways that are hard to trace, and runtime monitoring needs explanations that name a responsible step (software engineering for LLM-based systems).
The judge then puts an LLM into the debugging loop itself, and its reliability has to be measured (software engineering with LLMs).
A judge is an LLM whose answer decides what a developer fixes next.
Trusting it on every run costs calls, and on \taub{} it was never more accurate than the rules alone.
Trusting it too rarely wastes its help.
The gate is where a tool decides to trust the judge, so we study it as a cost-and-trust question. We ask four things: what a judge costs per diagnosis, when it beats the rules, when it does not, and how stable the answer is across repeated runs and two judge families.
We do not claim to make the judge more trustworthy, and we make no safety or alignment claim.
Our main observation is where the judge helps: on short, simple logs and at one rule score. It rests on exploratory analyses (Section~\ref{sec:added}): a free rule (one that needs no judge call to choose where to ask) that asks on the shortest logs first matched Tracedown's score at the same call budget and beat it at smaller budgets. The gate's gain may therefore owe more to log length than to the engine's score. We cannot separate the two: 25 to 27 of the gate's net gain of 27 to 29 runs comes from the 40 runs at one score level (0.50), and 32 of those 40 are among the 45 shortest logs.

Early single runs, made before the protocol was fixed, suggested that the rule matters.
With the default threshold, Tracedown asked the judge on 66 of 126 algorithm-generated Who\&When runs but only 5 of 58 hand-crafted runs, and the judge's gain differed accordingly.
On \taub{} \citep{yao2024taubench} the gate opened on 487 of 499 test runs, and the judge's step accuracy was below the rules' in every run we made (Section~\ref{sec:tau}).

This paper asks four questions:\par
\noindent \textbf{RQ1.} How much of the judge's benefit comes from where it is asked, rather than from the model?\par
\noindent \textbf{RQ2.} Does restricting the judge to the rules' top three candidates beat letting it choose freely, and at what cost?\par
\noindent \textbf{RQ3.} Does voting over several judge answers help enough to pay for itself?\par
\noindent \textbf{RQ4.} Does a policy chosen on held-out data transfer to \taub{}, where the judge lowered step accuracy? We treat this question as exploratory, because the \taub{} test set was scored during engine development (Section~\ref{sec:setup}).\par
The question is about the consultation policy, not about Tracedown: we hold the engine and the judge fixed and vary only when the judge is consulted.

\noindent\textbf{Terms.} \emph{Step@1} is the share of runs whose top finding is the labeled step. The \emph{gate} opens, and the judge is asked, when the rules' best score $s^\ast$ is below the threshold $\tau$. \emph{Algorithm-generated} and \emph{hand-crafted} are the two Who\&When subsets (126 and 58 runs; Section~\ref{sec:setup}). Policies S0--S8 are nine rules for when to ask the judge (for example S0 never, S3 the default gate, S5 always); they are defined in Section~\ref{sec:method}. Tests C1--C6 are the six pre-set comparisons of Section~\ref{sec:setup}. \emph{Category agreement} is the share of runs whose predicted failure category equals the reference category (\taub{} only).

\noindent\textbf{Contributions.}
(1)~A controlled way to compare when to consult an LLM judge: nine policies (S0--S8) on one engine, so only the policy changes. It gives measured results on three benchmarks: where the judge's gain sits, what it costs per diagnosis, and which common add-ons (top-three restriction, voting, a tuned trust rule) do not pay.
(2)~An exploratory observation from analyses added after the main results were seen (Sections~\ref{sec:added} and~\ref{sec:tau} and Appendix~\ref{app:more}): the gain sits in short logs and at one rule score, which overlap, and a free length rule matches the score gate at the same budget. The analyses are the default gate replayed on five always-ask runs, a split by log length, a length-only gate replay, an equal-budget comparison of ways to choose the runs sent to the judge, a breakdown by score level, a cascade baseline, a dollar estimate, a break-even check, the judge's calibration, two Gemini judges on Who\&When, four more always-ask runs on \taub{} and a 50-run human check of the \taub{} labels.
(3)~A negative result on \taub{}: the judge helped on Who\&When and on TraceElephant (not measurably on its SWE-Agent runs) and did not help on \taub{}. The \taub{} loss is not significant after correction and rests on mechanical labels (a 50-run check by one author points the same way), so we do not claim a general domain effect.
(4)~An open reference implementation (Tracedown) and a replication package with every judge answer, per-run outcomes and scoring scripts, under a protocol fixed before the new runs (deviations are listed in Section~\ref{sec:setup}).

The paper is organized as follows. Section~\ref{sec:related} reviews related work, Section~\ref{sec:method} describes the engine, the judge and the nine policies, and Section~\ref{sec:setup} the setup. Section~\ref{sec:results} gives the results on three benchmarks. Sections~\ref{sec:discussion}, \ref{sec:threats} and~\ref{sec:conclusion} give the discussion, the limits and the conclusion.

\section{Background and Related Work}\label{sec:related}
\textbf{Failure attribution.}
\citet{zhang2025whowhen} define the \emph{decisive error} of a failed multi-agent run as the earliest agent action whose correction would turn the failure into a success, and release Who\&When, 184 failed runs labeled by experts.
They compare three GPT-4o judges: all at once, step by step and binary search.
All at once is best at naming the agent; step by step is best at naming the step; accuracy falls as logs get longer.
MAST is a taxonomy of why multi-agent systems fail \citep{cemri2025mast}.
AgentDebugX packages detection, attribution, recovery and rerun, and reports 28.8\% strict agent-and-step accuracy on Who\&When with a 9B open-weight backbone, given the reference answer \citep{zhu2026agentdebugx}.
\citet{xu2026auditing} show that simple predictors can match LLM judges on attribution benchmarks by using surface cues, and recommend tests that separate checking from cue use. \citet{naagarajan2026structural} report that a rule naming the last step is right 67\% to 96\% of the time on some labeled sets they study, so scores need such baselines; on Who\&When this baseline scores 0.8\% and 12.1\% (Section~\ref{sec:results}).

\textbf{Newer methods and benchmarks.}
Newer methods add structure or training. EMFA, an error-propagation method, models how errors propagate through dependencies and loops and checks candidates with an LLM \citep{liao2026emfa}; StepFinder scores steps with a trained network \citep{zhu2026stepfinder}.
With a GPT-4o backbone and without the reference answer, EMFA reports step accuracy of 50.0\% (algorithm-generated) and 32.8\% (hand-crafted) \citep{liao2026emfa}.
We do not compare against these: the backbones differ, their scoring rules may differ from ours, and our question is the consultation policy.
Who\&When Pro adds 12,326 failed runs with injected errors \citep{liu2026whowhenpro}. CatchBench reports, on the same 126 algorithm-generated runs, 45.2\% top-1 for GPT-5.5 against 21.1\% for the best structural method \citep{zhao2026catchbench}, close to our judge-alone (46.8\%) and rules-only (21.4\%) figures. TraceElephant reports that at least 21\% of Who\&When instances cannot be reliably attributed from output-only logs \citep{chen2026elephant}. On its own full-trace benchmark, with ground truth available and averaged over configurations, dynamic re-execution scores 33.3\% against 30.3\% for the best static technique \citep{chen2026elephant}.

\textbf{Where this paper sits.}
Table~\ref{tab:position} sets the closest approaches side by side. They differ in one thing: what decides when the expensive step runs. LLM judges run on every failed run \citep{zhang2025whowhen}. AgentDebugX escalates ambiguous cases \citep{zhu2026agentdebugx}. Cascades, routers and selective prediction usually tune or learn a confidence cutoff \citep{chen2023frugalgpt,ong2025routellm,geifman2017selective}. JEV-as-a-Judge accepts a cheap judge when it is confident, with a threshold chosen on labeled examples \citep{li2026jev}. This paper fixes the cutoff on a rule score and measures what it does for step-level failure attribution. AgentDebugX motivates escalating only ambiguous cases but does not test an escalation rule \citep{zhu2026agentdebugx}. Among the attribution methods we found, none studies when a hybrid should consult its judge.

\begin{table}[t]
\caption{What decides when the expensive step runs, as described in the cited work.}\label{tab:position}
\begin{tabular}{@{}p{2.5cm}p{2.1cm}p{3.7cm}p{2.5cm}@{}}
\toprule
Approach & First stage & Trigger for the expensive step & Task\\
\midrule
LLM judges \citep{zhang2025whowhen} & none & every run & Failure attribution\\
AgentDebugX \citep{zhu2026agentdebugx} & -- & ambiguous cases & Failure attribution\\
Cascades, routing, selective prediction & cheap predictor & tuned or learned confidence cutoff & Various\\
JEV-as-a-Judge \citep{li2026jev} & cheap judge & judge not confident; threshold set on labeled examples & Judging model outputs\\
This paper & rule engine & rule score below a fixed cutoff; nine policies compared & Failure attribution\\
\bottomrule
\end{tabular}
\end{table}

\textbf{Fault localization.}
Software fault localization ranks program elements by how likely they contain a fault \citep{wong2016survey}.
Tracedown's walk-back resembles a dynamic data-flow analysis: it follows values one step copied from another.

\textbf{LLM judges and voting.}
LLM judges agree well with human preferences in some settings but show position and verbosity biases \citep{zheng2023judge}.
Sampling several reasoning paths and taking the majority answer improves reasoning accuracy \citep{wang2023selfconsistency}; S7 tests whether that holds for step attribution. ECHO votes with confidence weights over a panel of differently prompted analysts \citep{banerjee2025echo}; S7 instead votes over repeated answers to one prompt.

\textbf{Agent observability.}
The OpenTelemetry generative-AI semantic conventions define attributes for each \emph{span}, the logged record of one model or tool call \citep{otel-genai}.
Tracedown records spans with these \texttt{gen\_ai.*} attributes plus a small \texttt{tdn.*} namespace for data flow and replay. The rules need, for each run, the ordered spans with a step index (\texttt{tdn.step}), the run outcome (\texttt{tdn.run.outcome}) and the declared tools (\texttt{tdn.tools.available}); our converters for Who\&When and \taub{} add these.

\section{Method}\label{sec:method}
Fig.~\ref{fig:pipeline} shows the pipeline. Only the shaded gate changes between policies.

\begin{figure}[t]
\centering
\begin{tikzpicture}[
  font=\footnotesize,
  box/.style={draw, rounded corners=2pt, align=center, minimum height=7mm, minimum width=15mm, inner sep=2pt},
  dec/.style={draw, diamond, aspect=2.0, align=center, inner sep=0.5pt, fill=OIamber!40},
  arr/.style={-{Stealth[length=1.6mm]}, semithick}]
\node[box, fill=gray!10] (run) at (0,0) {Failed\\run};
\node[box, fill=OIblue!15] (det) at (20mm,0) {11 rule\\detectors};
\node[box, fill=OIblue!15] (walk) at (40mm,0) {Link and\\walk back};
\node[box, fill=OIblue!15] (rank) at (62mm,0) {Rank\\findings};
\node[dec] (gate) at (62mm,-16mm) {$s^\ast<\tau$?};
\node[box, fill=OIgreen!25] (judge) at (38mm,-16mm) {LLM judge\\(capped 0.9)};
\node[box, fill=gray!5] (verdict) at (10mm,-16mm) {Verdict: step,\\agent, evidence};
\draw[arr] (run) -- (det); \draw[arr] (det) -- (walk); \draw[arr] (walk) -- (rank);
\draw[arr] (rank) -- (gate);
\draw[arr] (gate) -- node[above, pos=0.65]{yes} (judge);
\draw[arr] (judge) -- (verdict);
\draw[arr] (gate.south) -- ++(0,-4mm) -| node[pos=0.25,below]{no: rules' verdict stands} (verdict.south);
\node[align=left, anchor=north west, font=\scriptsize] at (-7mm,-31mm)
 {S0 never ($\tau{=}0$) \quad S3 $\tau{=}0.8$ (default) \quad S4 $\tau{=}0.9$ \quad S5 always\\
  S2 judge only, no rule candidates \quad S6 judge picks from rules' top 3\\
  S7 vote over $k{=}3$ or 5 answers \quad S8 trust rule tuned on held-out data};
\end{tikzpicture}
\caption{Gated hybrid attribution. Rules run on every failed run; the judge is consulted when the best rule score $s^\ast$ is below the threshold $\tau$. Policies S0--S8 differ only in the gate and in what the judge sees.}
\label{fig:pipeline}
\end{figure}

\subsection{Rule engine}
\textbf{Detect.} Eleven detectors read the run: tool errors, wrong tool, point of no return (the first state-changing call in a failed run), loops, retrieval quality, prompt injection, context-window pressure, memory consistency, planning, unsupported claims, and run status.
Each finding names a step, a category, a confidence and its evidence.
A finding is a \emph{symptom} (where a failure showed up, such as a tool rejecting an argument) or a \emph{suspect} (a step that looks wrong in itself).

\textbf{Link.} Step $B$ depends on step $A$ when a value from $A$'s output appears verbatim in $B$'s input: an identifier, a date, a sentence or a number of 100 or more. Short common values are ignored.

\textbf{Walk back.} From each symptom the engine follows dependencies backwards. If an upstream step was flagged as a suspect, the earliest such step is the root cause. If none was flagged and a tool failed, the model step whose value reached the tool's arguments is blamed, with confidence 0.88 when the tool's error names that value and 0.7 otherwise. A tool that failed on valid arguments (a timeout, a server error) is blamed itself.

\textbf{Rank.} A root cause found by the walk-back is multiplied by 1.2, a symptom with a known cause by 0.8, and a retrieval or memory read that no later step used by 0.6. A \emph{wording finding} (one about what the agent said, such as an unsupported claim, rather than what it did) in a run that changed state is multiplied by 0.7 and never outranks the best action finding. Scores are capped at 0.99. The top finding, with score $s^\ast$, is the verdict and the next two are alternatives.
The scores only order suspects; they are not calibrated probabilities (Section~\ref{sec:discussion}).
Listing~\ref{lst:run} shows one \taub{} run as the rules and the judge handle it.
\begin{lstlisting}[float=t,caption={One \taub{} run (retail task 34, run 0). The agent sent the field \texttt{state} where the task expects \texttt{province}. The rules score the step 0.66, below 0.8, so the judge is asked and names the same step. The step agrees with the mechanical label; the category differs.},label={lst:run}]
[11] USER: ... could you just change the delivery address to my place in NYC? ...
[13] TOOL modify_pending_order_address({"address1": "224 Elm Street",
     "address2": "Suite 491", "city": "New York", "country": "USA",
     "order_id": "#W1845024", "state": "NY", "zip": "10108"}) -> {...}
OUTCOME: tau-bench reward 0.0: the task was not completed correctly

Expected: modify_pending_order_address({... "province": "NY" ...})
Rules, top three : unverified_action@13, wrong_tool@13, hallucination@15
Best score s*    : 0.66 < 0.8, so the judge is asked
Judge answer     : step 13, category wrong_tool, confidence 0.3
Final verdict    : wrong_tool@13
Mechanical label : used_wrong_tool_argument@13
\end{lstlisting}

\subsection{Judge}
The judge receives a compact transcript of the run and the rules' candidates, and returns a step, a failure category and a confidence.
Its finding has confidence $\min(0.9,\,0.6+0.3c)$ for judge confidence $c$ and joins the ranked list. Like a rule's root cause it is multiplied by 1.2 and capped at 0.99. Ties go to the earlier step, so a high-scoring rule finding can still outrank it. The transcript lists up to 120 steps, with messages clipped to 400 characters, tool arguments to 300 and results to 250. The prompt shows the rules' top five candidates.
If it blames a model turn that proposed a plan and a later state-changing call carried the plan out, the later call is blamed, with the plan step as evidence.
If the judge fails or returns malformed output, the rules' verdict stands.
The prompt is the unchanged \texttt{build\_prompt} of the released code and is listed in the replication package. Listing~\ref{lst:prompt} gives its structure.
\begin{lstlisting}[float=t,caption={Structure of the judge prompt used by S3 and S5 (abridged from \texttt{build\_prompt}, with the category descriptions shortened; the transcript and the candidate lines are filled in for each run). S2 omits the candidates block.},label={lst:prompt}]
You are debugging a failed AI agent run. Find the EARLIEST step where the
agent went wrong (the root cause, not where the failure became visible).

Categories:
- wrong_tool: the agent called a tool/action it should not have
- bad_llm_output: right action, wrong argument value
- incomplete_task: the agent stopped before doing everything the user asked
- policy_violation: the action broke a stated rule
- hallucination: the final reply states something false or unsupported
- other: none of the above

Automatic checks flagged (may be wrong):
- step <n>: <label> (<title>)            [the rules' top five candidates]

Run transcript:
REQUEST: ... / [n] USER: ... / [n] AGENT SAYS: ... / [n] TOOL name(args) -> result
OUTCOME: ... / FINAL REPLY: ...

Answer with JSON only: {"step": <int>, "category": "<category>",
"confidence": <0..1>, "explanation": "<one sentence>"}
\end{lstlisting}

\subsection{Policies under study}
Table~\ref{tab:policies} lists the nine policies. The engine, judge and prompts are the same in every row; only the rule for asking changes.
\begin{table}[t]
\caption{The nine consultation policies. $s^\ast$ is the rules' best score and $\tau$ the gate threshold ($\tau$ is unrelated to \taub{}).}\label{tab:policies}
\small
\begin{tabular}{@{}llp{7.4cm}@{}}
\toprule
ID & Name & When the judge is asked, and what it sees\\
\midrule
S0 & Rules only & Never.\\
S1 & Baselines & Never. Random, first failure-looking output, last step, first agent turn (on \taub{}: first tool error, last model turn, first write call and last write call).\\
S2 & Judge alone & Every run; the transcript without rule candidates. Its answer is the verdict.\\
S3 & Gate, $\tau=0.8$ & When $s^\ast<0.8$ (the default).\\
S4 & Gate, $\tau=0.9$ & When $s^\ast<0.9$.\\
S5 & Always ask & Every run.\\
S6 & Rerank & Every run; only the rules' top three, and it must pick one.\\
S7 & Vote & $k\in\{3,5\}$ independent S5 answers; majority step. Ties go to the step the rules ranked higher, then to the earliest step.\\
S8 & Tuned trust rule & The judge is trusted only if a rule chosen on development data says so. Ten candidates in four families: (a) its step is in the rules' top three; (b) $s^\ast<t$, $t\in\{0.6,0.7,0.8,0.9\}$; (c) both, for the same four $t$; (d) its own confidence is at least 0.7. The best on development data is applied once to the test halves; ties go to the first listed.\\
\bottomrule
\end{tabular}
\end{table}
Algorithm~\ref{alg:gate} gives the gated procedure used by S3 and S4. The other policies change only the test in line~4, the candidates the judge sees, or the number of calls.
\begin{algorithm}[t]
\caption{Gated attribution for one failed run}\label{alg:gate}
\begin{algorithmic}[1]
\Require failed run $r$, threshold $\tau$ (default 0.8), judge $J$
\Ensure verdict: step, failure category, evidence
\State $F \gets$ findings of the 11 rule detectors on $r$
\State link steps, walk each symptom back to its earliest suspect, apply the rank multipliers, cap scores at 0.99
\State $s^\ast \gets$ score of the top-ranked finding in $F$
\If{$s^\ast < \tau$} \Comment{the rules are unsure}
  \State $j \gets J(r,\ \text{rules' top five candidates})$ \Comment{one judge call}
  \If{$J$ answered}
    \State add $j$ to $F$ with confidence $\min(0.9,\,0.6+0.3c)\times1.2$, capped at 0.99
  \EndIf
\EndIf
\State \Return the top-ranked finding in $F$ \Comment{ties go to the earlier step}
\end{algorithmic}
\end{algorithm}
The default $\tau=0.8$ was set as a constant when the judge was first added to Tracedown (30 October 2026), before any judge results existed, and was not tuned on these data. We keep it as the reference setting, do not claim it is optimal, and test how much the value matters. The rules' scores are clustered, so any cut between 0.7 and 0.9 gives almost the same gate: 0.9 opens only 3 more of the 184 runs and gives the same step@1, and the cut chosen on the development halves (S8) is 0.7, tied with both. S3, S4 and S8 are therefore nearly one gate, and the nine policies are not nine independent designs.

\section{Experimental Setup}\label{sec:setup}
\subsection{Data}
\textbf{Who\&When} \citep{zhang2025whowhen} has 126 algorithm-generated runs from CaptainAgent teams \citep{song2024captainagent} (about 9 steps each in our copy) and 58 hand-crafted runs from Magentic-One \citep{fourney2024magentic} (about 52 steps each in our copy), each labeled by experts with the decisive agent and step.
Each history entry becomes one or more spans tagged with its original index and agent. Code-execution output becomes a tool span marked failed when it shows an error; web and file-browsing turns become read-only tool spans.
When the engine blames code output, the prediction is the message that wrote the code, matching how Who\&When labels it.
The primary setting is \emph{without ground truth}: the judge does not see the correct final answer.

\textbf{\taub{}} \citep{yao2024taubench} is a benchmark of airline and retail customer-service tasks with a simulated customer; its code repository publishes trajectories of real models.
We use failed runs only: 298 GPT-4o runs as development data and 499 Claude 3.5 Sonnet runs as test data.
A reference step is derived mechanically from the expected database-changing actions: the first write call that deviates from them. Of the 499 test runs, 383 have such a single step.
A 50-run sample was relabeled by a second AI system (Microsoft Copilot, not reviewed by a person); it agreed with the mechanical label in 25 of 48 decided runs (52\%). A check by one of the authors on 50 runs is reported in Section~\ref{sec:tau}.
We therefore treat \taub{} as a transfer check, not as the main result.

\textbf{TraceElephant} \citep{chen2026elephant} is a third benchmark, used once with the frozen setting on 106 test runs; its data, conversion and split are described in Section~\ref{sec:te}.

\textbf{Splits.} Only S8 is tuned. Each Who\&When subset is split in half, stratified, with seed 20261104 (63/63 and 29/29 runs); the run identifiers are committed before any new judge call. S8 is chosen on the Who\&When development halves (92 runs) and scored on the test halves (63 and 29 runs). Every fixed setting is reported on all runs.

\subsection{Metrics}
\emph{Step@1}, the primary metric, counts a run as correct when the top finding is the labeled step (exact 0-based index on Who\&When; the labeled tool call or the model turn that emitted it on \taub{}).
\emph{Step@3} uses the top three findings. \emph{Agent@1} checks the agent on Who\&When.
Our scoring is exact match; the official Who\&When script accepts a step when the label is a substring of the prediction, which is more lenient.
We also report judge calls and tokens per diagnosis, and classify each miss as too early, too late, or right agent with wrong step.

\subsection{Models and runs}
The judges are Claude Sonnet~5.5 (\texttt{claude-sonnet-5-5}, primary) and Claude Haiku~5.5 (\texttt{claude-haiku-5-5}). Two Google models, Gemini~3.5 Flash-Lite and Gemini~3.8 Flash, were added for an exploratory check on Who\&When only (Section~\ref{sec:added}).
The judge client sends temperature 0 and drops the setting when the API rejects it, as Haiku~5.5 did; we did not record whether Sonnet~5.5 accepted it, so the Claude judges run at temperature 0 or at the API default. The output budget is 4,000 tokens.
S5 is run five times independently; runs 1--3 and 1--5 form S7, and the spread of the five runs measures run-to-run variation. The runs were made in this order (dates are US Eastern time; the released call logs use UTC):
\begin{itemize}
\item \emph{30 and 31 October 2026.} The S3 results (Haiku on 30~October, Sonnet on 31~October). The S3 rows in the tables are scored offline on the frozen commit from those saved answers, with no new calls; S5 run 1 reuses them on the 71 runs where the gate opened and asks the judge on the other 113.
\item \emph{4 November.} The new Sonnet runs on Who\&When, with model string \texttt{claude-sonnet-5-5}. The released call logs hold the request identifier, token counts, latency and prompt hash of each of the about 1,330 requests; the run times are in the logs.
\item \emph{4--5 November.} The \taub{} test runs (also Sonnet 5.5) and the new Haiku 5.5 runs; one missing answer in each Haiku setting was refilled on 5 November. On \taub{} test we ran S3, S5, S2 and S6 once each with Sonnet 5.5; S4 and S7 were not run there, and Haiku 5.5 was not run on \taub{} with the frozen engine.
\item \emph{30 November.} The two Gemini models, on Who\&When only (Section~\ref{sec:added}).
\item \emph{30 November and 1 December.} Four more Sonnet always-ask runs on \taub{} (Section~\ref{sec:tau}).
\item \emph{4 December.} On TraceElephant, Sonnet~5.5 was asked on every test run five times, with the same client, prompt and output budget (Section~\ref{sec:te}).
\end{itemize}

\subsection{Statistics}
Rates are reported with counts and 95\% percentile bootstrap intervals (ranges found by resampling the runs 10,000 times, seed 20261104) \citep{efron1993bootstrap}.
Six comparisons are tested with the exact McNemar test \citep{mcnemar1947}, which compares two policies on the same runs by counting the runs only one of them gets right, separately per test set. A Holm correction \citep{holm1979} adjusts the $p$-values for running several tests: C1 S3 vs S0; C2 S5 vs S3; C3 S5 vs S2; C4 S6 vs S5; C5 S7 ($k=5$) vs S5; C6 S8 vs the best fixed setting on development data. C5 was not run on \taub{}, so the \taub{} family has five tests.
The early S3 answers (30 and 31 October) were seen before the protocol was fixed on 4 November, so C1 is not a fully confirmatory test.
A policy \emph{fixes} a run when the baseline is wrong and the compared policy is right, and \emph{breaks} it in the reverse case.
A difference counts as a finding only if its paired interval excludes zero and its test survives correction.
With 58 hand-crafted runs, one run is 1.7 points; we report that subset as estimates.
The added analyses of Section~\ref{sec:added} and Appendix~\ref{app:more} that compare ways of choosing runs use the same percentile bootstrap, but one resample of the cases is shared by all five judge runs, and we report the outer limits over seeds 1 to 5 (they differ by under 0.4 points between seeds).

\subsection{Use of AI tools}\label{sec:ai}
The authors used Claude (Anthropic) to help draft and revise the manuscript text and to write the analysis scripts. The study design, the experiments, the choice of analyses and the interpretation of the results are the authors'. AI models were also part of the experiments: Claude Sonnet~5.5 and Haiku~5.5 as judges, Gemini~3.5 Flash-Lite and Gemini~3.8 Flash (Google) as judges in a second-family check, and Microsoft Copilot as a second labeler of 50 \taub{} runs (Section~\ref{sec:setup}). Gemini and Copilot were not used to write the manuscript or the scripts, and no other AI tool was used for either. The authors reviewed and edited all content and take full responsibility for it.

\subsection{Changes and deviations}
\textbf{Changes to the engine.} All are listed in the replication package.
\begin{itemize}
\item[(i)] A software development kit (SDK) bug dropped read-only declarations, so browsing counted as state-changing; fixed.
\item[(ii)] Code-output findings were mapped to the output rather than the message that wrote the code; fixed.
\item[(iii)] The claim splitter split sentences at every period, creating false unsupported-claim findings on URLs and decimals. It was committed together with a trace importer, 32 minutes after the first Who\&When scoring; the commit records the effect on both benchmarks. After the fix, hand-crafted step@1 rose from 10.3\% to 19.0\% and algorithm-generated results did not change.
\end{itemize}
On \taub{}, seven rule changes and two judge changes were made on development data before the test set was scored. The test set was then re-scored after fix~(iii) and after a ranking change. Rules-only step@1 was 65\%, 68\% and 74\% across engine versions.
New runs use one frozen commit, \texttt{00550a9}.

\textbf{Deviations from the protocol.}
\begin{itemize}
\item The rule S8 chose on Who\&When is applied unchanged to the \taub{} test set. We ran the \taub{} development set (216 runs with a single reference step) only after seeing the test results, and report it as a separate, exploratory analysis (Section~\ref{sec:tau}); it does not change S8.
\item Further analyses (Sections~\ref{sec:added} and~\ref{sec:tau}) were run between 30 November and 4 December 2026, after the main results were seen. They are exploratory and not part of the Holm families. Most reuse saved answers. Two made new API calls: the second judge family on Who\&When and four more always-ask runs on \taub{}.
\item The TraceElephant check (4 December 2026) followed a plan fixed before the first judge call. Two departures: the runner's cost projection (as printed, about 12.3 USD for all 530 calls; we cannot reproduce it, and recomputing from the call log at that point gives 11.9 USD) passed the plan's 12 USD stop line after 94 calls, and we continued with the author's approval (final cost about 12.5 USD); and the plan's rule for calling the rules ``not applicable'' (fewer than half of the detector types can fire) was ambiguous, because only four detector types fire on Who\&When too, so we did not apply it. No rule, threshold or prompt changed after the first judge call.
\end{itemize}

\section{Results}\label{sec:results}
\noindent\textbf{Results at a glance.}
\begin{itemize}
\item[(i)] Asking the judge only when the rules are unsure works on algorithm-generated runs: accuracy doubles (21.4\% to 42.9\%) while the judge sees 66 of these 126 runs (71 of all 184 runs) (Sections~\ref{sec:overall} and~\ref{sec:gate}).
\item[(ii)] Asking on every run adds little: 3.2 points on run 1 (2.4 to 4.0 across five runs) for 1.9 times the calls on algorithm-generated runs, and the gain is not established after correction (Sections~\ref{sec:overall} and~\ref{sec:cost}).
\item[(iii)] Handing the judge a short list from the rules lowers accuracy, because the list often misses the answer (Section~\ref{sec:rerank}).
\item[(iv)] On \taub{} step accuracy was lower with the judge than with the rules alone in all five runs (73.6\% against 68.9\% to 73.1\%; the first run is not significant after correction), and a rule for when to trust it did not carry over (Section~\ref{sec:tau}).
\item[(v)] In an exploratory replay, a free gate that asks on the shortest logs first matched Tracedown's score gate on algorithm-generated runs, so the gate's gain tracks log length or the score level, which overlap (Section~\ref{sec:added}).
\end{itemize}
Table~\ref{tab:evidence} shows how firmly each claim is supported.
\begin{table}[t]
\caption{Evidence status of the main claims. ``Pre-set'' tests are the six comparisons C1--C6 of Section~\ref{sec:setup}; all other analyses are exploratory.}\label{tab:evidence}
\footnotesize
\begin{tabular}{@{}p{3.3cm}p{2.3cm}p{5.2cm}@{}}
\toprule
Claim & Benchmark & Status and result\\
\midrule
Gate beats rules alone & Who\&When, algorithm-generated & Pre-set test C1; survives Holm correction. The early S3 answers were seen before the protocol was fixed.\\
Gate beats rules alone & Who\&When, hand-crafted & Estimate only; 58 runs, $p=0.25$.\\
Always ask beats the gate & Who\&When & Pre-set test C2; not established after correction.\\
Top-three restriction lowers accuracy & Who\&When, algorithm-generated & Pre-set test C4; survives Holm correction.\\
Voting; tuned trust rule & Who\&When & Pre-set tests C5 and C6; no measurable change.\\
Judge below rules alone & \taub{} & Pre-set test C1; not significant after correction. The test set was seen during development and the labels are mechanical.\\
Gain tracks log length & Who\&When, TraceElephant & Exploratory; the length rule was chosen after the fact; no correction.\\
Gate beats rules alone & TraceElephant & Plan fixed before the first judge call; outside the Holm families. Clear on multi-agent runs, inconclusive on SWE-Agent runs.\\
Gemini and Haiku judges & Who\&When & Exploratory; uncorrected.\\
\bottomrule
\end{tabular}
\end{table}

\begin{sidewaystable}
\centering
\caption{Who\&When, without ground truth. Step@1 with count and 95\% bootstrap interval; step@3 and agent@1 as percentages. S5 over five runs: 46.0--48.4\% (algorithm-generated), 24.1\% in all five (hand-crafted). S8 is scored on the test halves only ($n=63$ and $29$). S2 returns one finding, so its step@3 equals step@1. The published GPT-4o row takes, in each column, the best of the three GPT-4o methods in \citet{zhang2025whowhen}.}
\label{tab:whowhen}
\setlength{\tabcolsep}{4pt}
\footnotesize
\begin{tabular}{@{}lll ccc ccc@{}}
\toprule
 & & & \multicolumn{3}{c}{Algorithm-generated ($n=126$)} & \multicolumn{3}{c}{Hand-crafted ($n=58$)}\\
\cmidrule(lr){4-6}\cmidrule(lr){7-9}
ID & Policy & Judge & Step@1 [95\% interval] & Step@3 & Agent@1 & Step@1 [95\% interval] & Step@3 & Agent@1\\
\midrule
S1 & Random (expected) & -- & 12.0 & 36.0 & 39.4 & 4.2 & 12.5 & 42.5\\
S1 & First failure-looking output & -- & 29/126 = 23.0 [15.9, 31.0] & 23.0 & 50.0 & 9/58 = 15.5 [6.9, 25.9] & 15.5 & 58.6\\
S1 & Last step & -- & 0.8 & 0.8 & 44.4 & 12.1 & 12.1 & 60.3\\
S1 & First agent turn & -- & 15.9 & 15.9 & 49.2 & 1.7 & 1.7 & 31.0\\
-- & Best published judge (per column) & GPT-4o & 16.6 & -- & 51.1 & 8.8 & -- & 53.4\\
\midrule
S0 & Rules only & -- & 27/126 = 21.4 [14.3, 28.6] & 33.3 & 50.8 & 11/58 = 19.0 [10.3, 29.3] & 31.0 & 51.7\\
S3 & Gate $\tau=0.8$ & Haiku 5.5 & 46/126 = 36.5 [28.6, 45.2] & 50.8 & 57.9 & 12/58 = 20.7 [10.3, 31.0] & 32.8 & 53.4\\
S3 & Gate $\tau=0.8$ & Sonnet 5.5 & 54/126 = 42.9 [34.1, 51.6] & 58.7 & 62.7 & 14/58 = 24.1 [13.8, 36.2] & 36.2 & 55.2\\
\midrule
S2 & Judge alone & Sonnet 5.5 & 59/126 = 46.8 [38.1, 55.6] & 46.8 & 65.9 & 12/58 = 20.7 [10.3, 31.0] & 20.7 & 56.9\\
S2 & Judge alone & Haiku 5.5 & 54/126 = 42.9 [34.1, 51.6] & 42.9 & 60.3 & 11/58 = 19.0 [10.3, 29.3] & 19.0 & 44.8\\
S4 & Gate $\tau=0.9$ & Sonnet 5.5 & 54/126 = 42.9 [34.1, 51.6] & 58.7 & 62.7 & 14/58 = 24.1 [13.8, 36.2] & 36.2 & 56.9\\
S5 & Always ask (run 1 of 5) & Sonnet 5.5 & 58/126 = 46.0 [37.3, 54.8] & 64.3 & 65.1 & 14/58 = 24.1 [13.8, 36.2] & 41.4 & 58.6\\
S5 & Always ask & Haiku 5.5 & 47/126 = 37.3 [29.4, 46.0] & 55.6 & 59.5 & 13/58 = 22.4 [12.1, 32.8] & 36.2 & 56.9\\
S6 & Rerank top three & Sonnet 5.5 & 28/126 = 22.2 [15.1, 30.2] & 33.3 & 49.2 & 14/58 = 24.1 [13.8, 36.2] & 31.0 & 65.5\\
S7 & Vote, $k=3$ & Sonnet 5.5 & 58/126 = 46.0 [37.3, 54.8] & 49.2 & 65.1 & 14/58 = 24.1 [13.8, 36.2] & 24.1 & 58.6\\
S7 & Vote, $k=5$ & Sonnet 5.5 & 59/126 = 46.8 [38.1, 55.6] & 50.0 & 65.9 & 14/58 = 24.1 [13.8, 36.2] & 24.1 & 58.6\\
S8 & Tuned trust rule (test-half subset) & Sonnet 5.5 & 27/63 = 42.9 [30.2, 55.6] & 58.7 & 61.9 & 6/29 = 20.7 [6.9, 37.9] & 31.0 & 55.2\\
\bottomrule
\end{tabular}
\end{sidewaystable}

\subsection{Overall accuracy}\label{sec:overall}
\begin{figure}[t]
\centering
\includegraphics[width=\columnwidth]{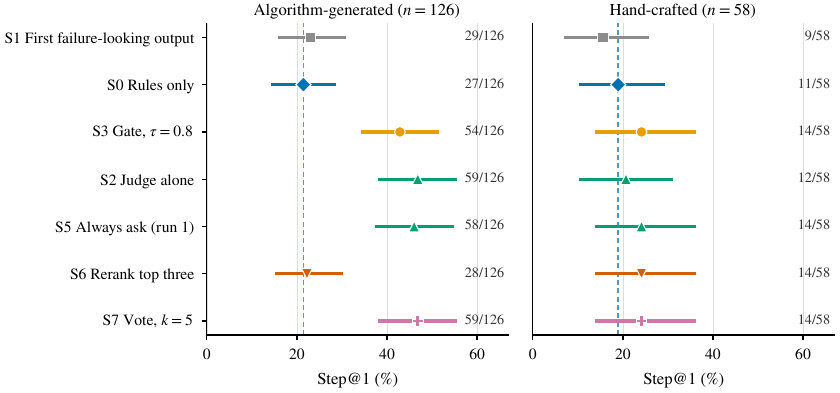}
\caption{Step@1 by policy on Who\&When (values from Table~\ref{tab:whowhen}). Dots are point estimates and bars are 95\% bootstrap intervals. The dashed line is the rules-only value. Labels on the right give correct runs out of all runs. On algorithm-generated runs the intervals of the gate, judge alone, always ask and voting overlap, and rerank top three is far lower.}
\label{fig:policies}
\end{figure}

The default gate roughly doubles accuracy on algorithm-generated runs and barely moves hand-crafted ones; asking on every run, or using the judge alone, adds little more.
Table~\ref{tab:whowhen} gives the Who\&When results. Fig.~\ref{fig:policies} shows the same step@1 values with their intervals.

\textbf{Rules against baselines.} On algorithm-generated runs, the rules alone (S0) are above the published GPT-4o judges without ground truth (21.4\% vs at most 16.6\%) but not above the first-failure baseline (23.0\%).
On hand-crafted runs, the rules alone are above every simple baseline and above the published GPT-4o judges (19.0\% vs at most 8.8\%), though the interval is wide.
The published GPT-4o numbers use a more lenient step-matching rule than ours.

\textbf{The default gate against the rules alone.} With the default gate, a Sonnet~5.5 judge doubles step@1 on algorithm-generated runs (21.4\% to 42.9\%), while the hand-crafted gain is 5.2 points (3 runs of 58) with heavily overlapping intervals.
Asking on every run (S5) and the judge alone (S2) both score about 46\% on algorithm-generated runs and 21--24\% on hand-crafted runs.
Asking the judge only when the rules are unsure (the default gate) beats the rules alone on algorithm-generated runs (C1; Holm-adjusted $p=4.5\times10^{-5}$) but not on hand-crafted runs (3 runs fixed, none broken, $p=0.25$).

\textbf{Asking on every run against the default gate.} Asking on every run fixed 4 more runs than the default gate and broke none, a gain of 3.2 points [+0.8, +6.3] (C2). The exact test gives $p=0.12$ (Holm-adjusted $p=0.5$), so by our rule it is not a finding. Pooling the five always-ask runs gives $p=0.023$ uncorrected (Appendix~\ref{sec:signal}). We therefore say the advantage of asking on every run is not established, and we do not say it is absent. S5 run 1 reuses the S3 answers on the 71 runs where the gate opened, so C2 compares two policies that share those answers. On hand-crafted runs the two settings are identical.

\textbf{Showing the judge the rules' candidates or not.} Showing the judge the rules' candidates (S5) or not (S2) makes no measurable difference (C3): 8 runs favor S5 and 9 favor S2 ($-0.8$ points [$-7.1$, $+5.6$], $p=1$); on hand-crafted runs 11 and 9 ($+3.4$ points [$-12.1$, $+19.0$], $p=0.82$).

\textbf{Threshold.} A threshold of 0.9 (S4) gives the same step@1 as 0.8 on both subsets (Table~\ref{tab:cost}).

\textbf{Haiku 5.5 (exploratory, uncorrected).} On algorithm-generated runs the Haiku judge alone reaches 42.9\% and always-ask 37.3\% (Table~\ref{tab:whowhen}). Sonnet beats Haiku under always-ask by 8.7 points [+1.6, +15.9] ($p=0.035$).

\subsection{Where the gain comes from}\label{sec:gate}
\begin{figure}[t]
\centering
\begin{tikzpicture}
\begin{axis}[
  ybar, bar width=9pt, width=\columnwidth, height=4.6cm,
  ymin=0, ymax=70, ytick={0,20,40,60}, ylabel={Step@1 (\%)}, ylabel style={font=\footnotesize},
  symbolic x coords={Asked,Not asked}, xtick=data,
  xticklabels={{Judge asked ($n=66$)},{Judge not asked ($n=60$)}},
  ticklabel style={font=\footnotesize},
  enlarge x limits=0.45,
  legend style={font=\scriptsize, at={(0.5,1.03)}, anchor=south, legend columns=3, draw=none},
  error bars/y dir=both, error bars/y explicit,
  error bars/error bar style={thin, gray}]
\addplot[fill=gray!35, draw=gray] coordinates {(Asked,10.6) +=(0,7.6) -=(0,6.1) (Not asked,33.3) +=(0,11.7) -=(0,11.7)};
\addplot[fill=blue!25, draw=blue!60] coordinates {(Asked,39.4) +=(0,12.1) -=(0,12.1)};
\addplot[fill=blue!60, draw=blue!80] coordinates {(Asked,51.5) +=(0,12.1) -=(0,12.1)};
\legend{Rules only (S0), Haiku 5.5 (S3), Sonnet 5.5 (S3)}
\end{axis}
\end{tikzpicture}
\caption{Algorithm-generated Who\&When runs split by the default gate ($\tau=0.8$). Bars: 10.6\%, 39.4\% and 51.5\% on asked runs; 33.3\% on the rest. The judge is asked on the runs where the rules are weakest; on runs it never sees, accuracy is the rules' 33.3\%. Whiskers: 95\% bootstrap intervals. Legend: gray is rules only (S0), light blue is the Haiku 5.5 gate (S3) and dark blue is the Sonnet 5.5 gate (S3); only the gray bar exists on the not-asked runs.}
\label{fig:gate}
\end{figure}
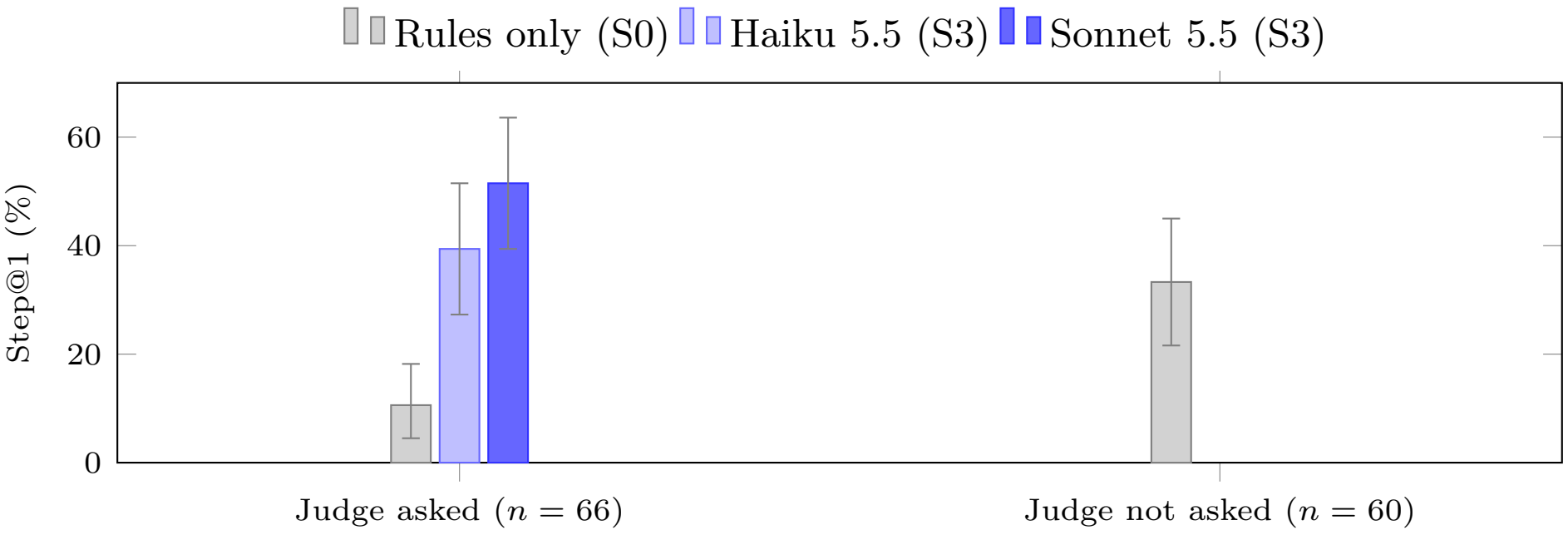

The next question is which runs carry this gain. All of it sits in the runs where the gate opens.
Because the gate depends only on the rules' scores, it splits the runs the same way for every judge, and runs it does not open keep the rules' answer.
Fig.~\ref{fig:gate} shows the algorithm-generated split.
On the 66 runs where the gate opened, the rules were right in 7 (10.6\%); the Sonnet judge was right in 34 (51.5\%) and the Haiku judge in 26 (39.4\%).
On the 60 runs where it did not open, the rules were right in 20 (33.3\%).
All differences between the default gate and the rules alone lie in the asked runs. With Sonnet, the judge fixed 32 runs and broke 5: a paired difference of +21.4 points [+12.7, +30.2] and $p=7.4\times10^{-6}$ (exact McNemar, C1). With Haiku it fixed 22 and broke 3 (+15.1 points [+7.9, +22.2], $p=1.6\times10^{-4}$). The Sonnet result survives Holm correction (C1); the Haiku test is exploratory and uncorrected.
Table~\ref{tab:outcomes} gives all four outcomes. The net gain is 27 runs (27 to 54 correct), and 27 asked runs stay wrong.

\begin{table}[t]
\caption{Outcomes of the default gate on algorithm-generated Who\&When runs ($n=126$, Sonnet 5.5, exact step). ``Rules'' is the engine without the judge; ``judge'' is the final answer after asking.}\label{tab:outcomes}
\begin{tabular}{@{}llr@{}}
\toprule
Gate decision & Outcome & Runs\\
\midrule
Asked (66) & Rules wrong, judge right & 32\\
 & Rules right, judge right & 2\\
 & Rules right, judge wrong & 5\\
 & Rules wrong, judge wrong & 27\\
\addlinespace
Not asked (60) & Rules right & 20\\
 & Rules wrong & 40\\
\bottomrule
\end{tabular}
\end{table}

On hand-crafted runs the gate opened only 5 times in 58. The judge was right in 4 of the 5 (rules: 1) and accuracy on the other 53 stayed at the rules' 18.9\%. The judge fixed 3 runs and broke none; with so few runs the test is not significant ($p=0.25$).
The gate rarely opens. The loop detector gives the top finding in 42 of 58 hand-crafted runs, against 59 of 126 algorithm-generated runs, and every loop-led run scores at least 0.8; the hand-crafted logs are also much longer (about 52 against 9 steps).

The existing runs cannot tell how the judge would do on the 60 and 53 runs it never saw. Asking on every run (S5) answers that question. On the 60 algorithm-generated runs where the gate did not open, the judge is right in 24 (40.0\%) against 20 (33.3\%) for the rules: four runs fixed, none broken, for 60 extra calls. The judge alone (S2) also gets 24. On the 53 hand-crafted runs S5 is right in 10 (18.9\%), the same as the rules, and S2 in 9 (17.0\%). Not asking on these runs therefore leaves a small gain on algorithm-generated runs and none on hand-crafted runs (C2, above).

\subsection{Two example runs}\label{sec:example}
Asking can fix a run or make it worse. Two runs show how.

\emph{A run the judge repairs.} Run 12 of the algorithm-generated set has five steps. The expert label names the agent Verification\_Expert and step~1. The rules point at step~4, the last step, with a best score of 0.5. That is below 0.8, so the gate opens. The judge answers step~1 and Verification\_Expert, and the run counts as correct. This is the pattern of the introduction: the rules flag where the failure became visible, and the judge goes back to where the mistake was made. At step 1, the Verification\_Expert supplied a stop list from its own unsupported knowledge and counted 12 stops between South Station and Windsor Gardens; the later code execution only confirmed the subtraction \texttt{14 - 1 - 1}, so the stop list itself was never verified.

\emph{A run the judge breaks.} Run 65 has six steps. The label is step~1, and the rules already point at step~1, but with a best score of only 0.3, so the gate opens. The judge names the right agent and moves the answer to step~3, which is wrong. A low score does not mean the rules are wrong, and five of the 66 asked runs go this way.

\subsection{Gate settings and cost}\label{sec:cost}
\begin{figure}[t]
\centering
\includegraphics[width=0.9\columnwidth]{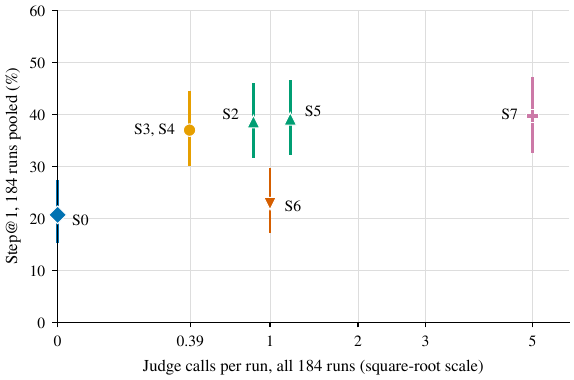}
\caption{Cost and accuracy on all 184 Who\&When runs. Calls per run come from the call logs (Table~\ref{tab:cost}). Step@1 pools the algorithm-generated and hand-crafted runs of Table~\ref{tab:whowhen}; bars are 95\% Wilson intervals for the pooled count, not the bootstrap intervals of that table. S3 and S4 have the same accuracy; S4 costs 0.40 calls per run. S2 and S5 both cost one call per run and are drawn apart so the markers do not overlap. The horizontal axis is a square-root scale.}
\label{fig:cost}
\end{figure}

The gate's gain comes at a call cost, which we turn to now. Over all 184 runs the default gate costs 0.39 calls per run (71 calls: 66 on the 126 algorithm-generated runs and 5 on the 58 hand-crafted runs); asking always costs 2.6 times as much for a gain that is not established.
\begin{table}[t]
\centering
\caption{Cost per diagnosis on Who\&When (184 runs, Sonnet 5.5). Tokens are input / output means per run from the call logs (S5: runs 2--5 pooled). S3 answers were collected before call logging existed, and S4 reuses them plus three new calls, so their tokens are not reported.}
\label{tab:cost}
\setlength{\tabcolsep}{3pt}
\begin{tabular}{@{}lccc@{}}
\toprule
Policy & Judge calls / run & Tokens / run & Step@1 alg / hand\\
\midrule
S0 rules only & 0 & 0 & 21.4 / 19.0\\
S3 $\tau=0.8$ & 71/184 = 0.39 & -- & 42.9 / 24.1\\
S4 $\tau=0.9$ & 74/184 = 0.40 & -- & 42.9 / 24.1\\
S2 judge alone & 1 & 4,206 / 487 & 46.8 / 20.7\\
S5 always & 1 & 4,318 / 510 & 46.0 / 24.1\\
S6 rerank & 1 & 4,354 / 309 & 22.2 / 24.1\\
S7 vote $k=5$ & 5 & 21,590 / 2,548 & 46.8 / 24.1\\
\bottomrule
\end{tabular}
\end{table}
Table~\ref{tab:cost} reports cost. Token use for S3 was not logged; its call count is 0.39 per run. The S3 Sonnet run made 142 calls: 71 in the reported setting and 71 in an extra setting that showed the judge the correct final answer. The extra calls are excluded from every number here. Table~\ref{tab:cost2} estimates dollar cost from the logged tokens of the always-ask runs. Fig.~\ref{fig:cost} plots accuracy against calls per run.

The rules' scores are clustered (raising the threshold from 0.8 to 0.9 opens only 3 more runs), so the informative contrast is the default gate against asking always: 113 more calls over 184 runs buy 46.0\% against 42.9\% (58 of 126 against 54 of 126; five runs: 46.0--48.4\%).
At the median 5.0 s per Sonnet call (Appendix~\ref{app:more}), the 113 calls the gate avoids come to about 9 minutes of serial judge time on these 184 runs ($113\times5.0$ s $=565$ s). The saving grows with the number of failed runs to diagnose.

\textbf{Dollar estimate.} Table~\ref{tab:cost2} prices the calls at the list price our runner used (2 USD per million input tokens and 10 USD per million output tokens for Sonnet~5.5, as checked on 4 December 2026), with the mean tokens per call of always-ask runs 2 to 5 (run 1's calls sit in a log that also holds calls with the correct answer shown). On Who\&When the default gate costs about 1 USD for the 184 runs and asking always about 2.5 USD. Per extra correct step over the rules that is about 0.03 USD for the gate and 0.07 USD for asking always. On \taub{} the gate asks on 380 of 383 runs, so it saves almost nothing, and both policies are below the rules. The gate figure is approximate, because the runs it asks may differ in length from the rest. We could not verify a price for Haiku~5.5, so we state cascade costs in calls only (Section~\ref{sec:levels}).

\begin{table}[t]
\centering
\caption{Estimated Sonnet 5.5 cost at list price (2 and 10 USD per million input and output tokens) from the logged tokens of always-ask runs 2 to 5: on average 4,318 input and 510 output tokens per call on Who\&When and 3,774 and 866 on \taub{}. Cost ranges are over those four logs; extra correct steps are over the five judge runs. Extra correct steps are counted over the rules alone.}
\label{tab:cost2}
\setlength{\tabcolsep}{3pt}
\begin{tabular}{@{}llcccc@{}}
\toprule
Benchmark & Policy & Calls & USD & Extra correct & USD per extra\\
 & & & in total & steps & correct step\\
\midrule
Who\&When (184) & Gate 0.8 & 71 & 0.97--0.98 & $+30$ to $+32$ & 0.030--0.033\\
Who\&When (184) & Always ask & 184 & 2.51--2.54 & $+34$ to $+37$ & 0.068--0.075\\
\taub{} (383) & Gate 0.8 & 380 & 6.14--6.17 & $-18$ to $-2$ & none\\
\taub{} (383) & Always ask & 383 & 6.19--6.22 & $-18$ to $-2$ & none\\
\bottomrule
\end{tabular}
\end{table}

The reported default gate is one run, and its gap to the five always-ask runs is 3.2 to 5.6 points (from unrounded counts). To cover the gate's own run-to-run noise, Section~\ref{sec:added} rebuilds the gate from each of the five always-ask runs. These are replays of saved answers, not new API calls. The gap between asking always and the rebuilt gate is then 2.4 to 4.0 points.

\subsection{Added analyses (exploratory)}\label{sec:added}
These analyses test how robust the gate's gain is. They have six parts: five replays of the default gate, a split by log length, a length-only gate, equal call budgets, a breakdown by score level with a cascade baseline, and further analyses. They were run between 30 November and 4 December 2026, after the main results were seen (the length-only gate on 2 December; the equal-budget, break-even and calibration analyses on 4 December). They are exploratory, and they are not among the six tests or the Holm families. All but the second judge family use only saved answers and call logs; the second judge family made new API calls.

\subsubsection{Five replays of the default gate}
 The default gate opens when $s^\ast<0.8$. We rebuilt it from each of the five always-ask runs. The judge call on an opened run is the same call S3 makes, so runs 2 to 5 are replays of saved answers and not new API calls. Run 1 reproduces the reported S3 exactly (54 of 126 and 14 of 58). On algorithm-generated runs the rebuilt gate is right on 54, 56, 55, 55 and 56 of 126 (42.9\% to 44.4\%), against 58, 59, 59, 60 and 61 for asking always (46.0\% to 48.4\%). The gap is 3.2, 2.4, 3.2, 4.0 and 4.0 points (range 2.4 to 4.0). On hand-crafted runs both policies are right on 14 of 58 (24.1\%) in all five runs, a gap of 0.0. The rules alone are right on 27 of 126 and 11 of 58. The five replays therefore cover run-to-run judge noise in the gate. The replays share answers with the always-ask runs, so we did not test the gap again.

\subsubsection{Log length}
 Table~\ref{tab:length} splits the runs by log length in steps (history entries). Algorithm-generated logs have 5 to 10 steps (median 10) and hand-crafted logs 5 to 130 (median 32.5). Of the 27 extra correct runs the default gate gains on algorithm-generated runs, 22 come from the 45 shortest logs (29 against 7 for the rules) and 5 from the 81 others (25 against 20). On the 38 longest hand-crafted logs the gate never opens. Domain, log length and the loop detector are confounded in these data. The benchmark with short logs is the one where the gate helped, and this paper cannot separate the three.
\subsubsection{Length-only gate}
\begin{figure}[t]
\centering
\includegraphics[width=0.95\columnwidth]{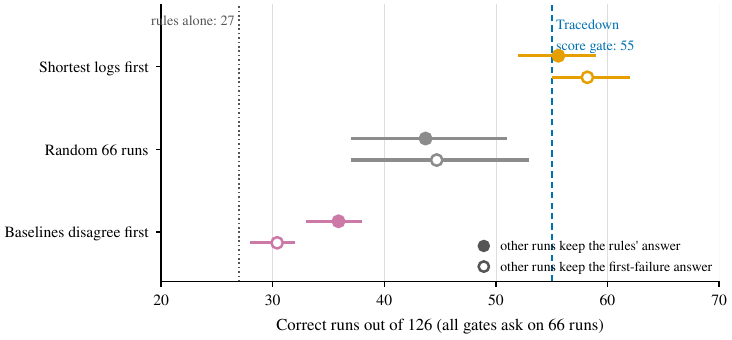}
\caption{Length-only gate on the 126 algorithm-generated runs (exploratory). Each gate asks the judge on 66 runs and uses the saved judge-alone answers. Dots are means over 2,000 random tie-breaks and bars their middle 95\%, which is not a confidence interval. Filled dots: the other runs keep the rules' answer; hollow dots: they keep the first-failure baseline's answer. The dashed line is the default Tracedown gate (one value, no tie-breaks).}
\label{fig:lengthgate}
\end{figure}

 Does the gate's gain depend on Tracedown's score? We replayed free gates over the saved judge-alone answers (S2), with no new calls (Fig.~\ref{fig:lengthgate}). Each gate asks on as many runs as the default gate: 66 of 126 and 5 of 58. On algorithm-generated runs, the default gate's 66 runs answered by the judge alone, with the rest keeping the rules' answer, give 55 correct. Asking on the 66 shortest logs gives 58.2 [55, 62] when the other runs keep the first-failure baseline's answer and 55.6 [52, 59] when they keep the rules' answer (2,000 random tie-breaks; the bracket is the middle 95\% of the tie-break draws, not a confidence interval). A random choice of 66 runs gives 44.7 [37, 53] and 43.7 [37, 51]. A gate that asks where three simple baselines disagree gives 30.4 and 35.9. A rule that ignores Tracedown's score therefore matched the default gate, and the gain tracks log length. On hand-crafted runs every gate gives 8.5 to 14 correct of 58, too few to separate. We chose the length rule after seeing Table~\ref{tab:length}, so this is not a blind test. Algorithm-generated logs have only 5 to 10 steps, so ``shortest first'' is a coarse split. The replay uses judge-alone answers, whereas S3 shows the judge the rules' candidates.
\begin{table}[t]
\centering
\caption{Gate behavior by log length (exploratory, added after the main results). Correct counts are runs with the exact step, Sonnet 5.5; always-ask is run 1.}\label{tab:length}
\setlength{\tabcolsep}{3pt}
\footnotesize
\begin{tabular}{@{}llcccc@{}}
\toprule
Subset & Steps (runs) & Gate opens & Rules & Default gate & Always ask\\
\midrule
Algorithm-generated & 8 or fewer (45) & 41 & 7 & 29 & 30\\
 & 9 or 10 (81) & 25 & 20 & 25 & 28\\
Hand-crafted & 24 or fewer (20) & 5 & 3 & 6 & 6\\
 & 25 or more (38) & 0 & 8 & 8 & 8\\
\bottomrule
\end{tabular}
\end{table}

\subsubsection{Equal call budgets on both benchmarks}
\begin{figure}[tb]
\centering
\includegraphics[width=\columnwidth]{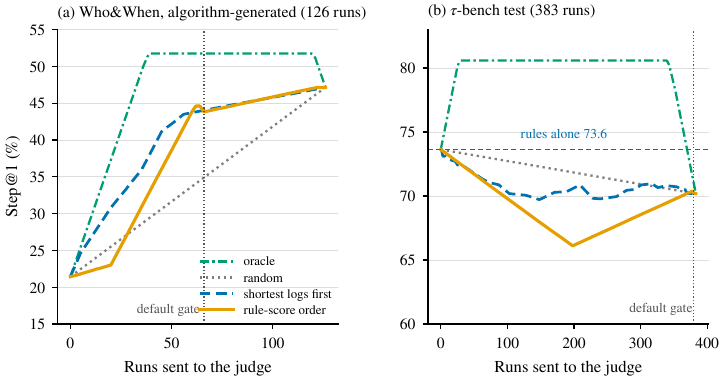}
\caption{Step@1 against the number of runs sent to the judge, for four ways of choosing the runs (exploratory; saved always-ask answers; the runs not asked keep the rules' answer). Lines are means over the five judge runs and 500 random tie-breaks. The dotted vertical line is the default gate's own budget. (a)~Algorithm-generated Who\&When runs; log length is the number of steps. (b)~\taub{} test runs with a single reference step; log length is the number of spans, and the dashed line is the rules alone.}
\label{fig:budget}
\end{figure}

 The replay above used one budget (the default gate's 66 runs) and the judge-alone answers. We repeated it with the five always-ask answers, so that runs not asked keep the rules' answer, at three budgets (Fig.~\ref{fig:budget}, Table~\ref{tab:budget}). The runs sent to the judge are chosen by the rules' score $s^\ast$ (lowest first), by log length (shortest first), at random, or by an oracle that knows where the judge helps. Ties are broken at random (500 draws) and the figures are means over the five judge runs. Log length is the number of history steps (Who\&When only) or the number of spans in the trace (both benchmarks; 10 to 21 spans for algorithm-generated runs and 5 to 56 on \taub{}). \par\medskip
At the default gate's budget on algorithm-generated runs the score order gives 43.8\% and shortest-first 44.0\% by steps and 42.1\% by spans. The paired bootstrap difference (shortest minus score order) is $+0.1$ points [$-4.0$, $+4.3$] by steps and $-1.9$ [$-6.7$, $+3.0$] by spans, so at that budget the two cannot be told apart. At smaller budgets shortest-first is better: with 33 asks by $+5.6$ [$+0.3$, $+11.6$] by steps and $+4.7$ [$-0.5$, $+10.3$] by spans, and with 20 asks by $+6.9$ [$+1.6$, $+12.5$] and $+6.0$ [$+0.8$, $+11.1$]. The score takes only seven values here (0.3 to 0.99), so a score order is coarse: with 20 asks it gives 23.0\%, below a random choice (25.5\%). \par\medskip
On \taub{} the picture differs. The score takes four values (0.55 on 198 runs, 0.66 on 180, 0.75 on 2 and 0.9 on 3) and is unrelated to log length (Spearman $-0.03$), the default gate opens on 380 of 383 runs, and no rule for choosing runs beat the rules alone (73.6\%) on average (the oracle, which cannot be built, did). Table~\ref{tab:budget} gives the means for 190 and 95 asks. Shortest-first beats the score order by $+3.9$ [$+1.6$, $+6.4$] with 190 asks and by $+0.5$ [$-1.5$, $+2.5$] with 95.
\par\medskip
These are replays of saved answers run after the main results were seen, and the length rule was chosen after the fact. The bootstrap resamples cases only, and the five judge runs come from one model.
\begin{table}[tb]
\centering
\caption{Step@1 (\%) at equal call budgets (exploratory; mean of the five always-ask runs). Rules alone: 21.4 on algorithm-generated runs and 73.6 on \taub{}; asking on every run: 47.1 and 70.2. The first row of each block is the default gate's own budget.}\label{tab:budget}
\setlength{\tabcolsep}{3pt}
\footnotesize
\begin{tabular}{@{}lccccc@{}}
\toprule
Asks & Score order & Shortest (steps) & Shortest (spans) & Random & Oracle\\
\midrule
\multicolumn{6}{@{}l}{\emph{Algorithm-generated Who\&When ($n=126$)}}\\
66 & 43.8 & 44.0 & 42.1 & 34.9 & 51.7\\
33 & 29.8 & 35.2 & 34.4 & 28.2 & 47.6\\
20 & 23.0 & 30.8 & 29.8 & 25.5 & 37.3\\
\multicolumn{6}{@{}l}{\emph{\taub{} test ($n=383$)}}\\
380 & 70.2 & -- & 70.2 & 70.2 & 71.0\\
190 & 66.4 & -- & 70.4 & 71.9 & 80.6\\
95 & 70.0 & -- & 70.5 & 72.8 & 80.6\\
\bottomrule
\end{tabular}
\end{table}

\subsubsection{Score levels and a cascade baseline}\label{sec:levels}
\textbf{Score levels.} The rules' best score $s^\ast$ takes few values. Table~\ref{tab:level} splits the 126 algorithm-generated runs by value. One level carries nearly all of the gain: the 40 runs at 0.50 hold 25 to 27 of the gate's net gain of 27 to 29 runs. The rules are right on none of these 40 runs and the judge on 25 to 27. On the 58 hand-crafted runs the 4 runs at 0.50 hold all of the net gain of 3 runs. On \taub{} the two main levels point in opposite directions: at 0.55 (198 runs) the gate loses 18 to 34 runs against the rules, and at 0.66 (180 runs) it gains 14 to 17.

Score level and log length overlap. Of the 40 runs at 0.50, 32 are among the 45 shortest logs. The net gain is $+21$ to $+23$ on the 32 runs that are both at 0.50 and short, $+4$ on the 8 at 0.50 that are not short, and $+1$ in each of the other two groups (9 and 17 asked runs). The data therefore cannot say whether log length, the score level or both explain the gain. They do show that it rests on 40 runs at one score value of one subset.

\begin{table}[t]
\centering
\caption{Gate gain by rules' best score on the 126 algorithm-generated runs (exploratory; $\tau=0.8$). Judge right is the range over the five always-ask runs. Net gain is judge right minus rules right on the runs the gate asks.}
\label{tab:level}
\setlength{\tabcolsep}{3pt}
\begin{tabular}{@{}lccccc@{}}
\toprule
$s^\ast$ & Runs & Asked & Rules right & Judge right & Net gain\\
\midrule
0.30 & 20 & yes & 6 & 8 & $+2$\\
0.50 & 40 & yes & 0 & 25--27 & $+25$ to $+27$\\
0.60, 0.72, 0.75 & 6 & yes & 1 & 1 & 0\\
0.90, 0.99 & 60 & no & 20 & 23--25 & 0\\
\midrule
All & 126 & 66 & 27 & 54--56 (gate) & $+27$ to $+29$\\
\bottomrule
\end{tabular}
\end{table}

\textbf{A cascade baseline.} A common alternative to a gate on the rules' score is a cascade: a cheap judge answers every run, and the costly judge is asked only where the cheap judge's step differs from the rules' step. We replayed this from saved answers, with Haiku~5.5 and Gemini~3.5 Flash-Lite as the cheap judge (one run each; for Gemini, its second always-ask run) and the five Sonnet runs as the costly judge (Table~\ref{tab:cascade}). On algorithm-generated runs the Gemini cascade is right on 56 to 59 of 126 runs, level with or above the gate (54 to 56), but it needs 90 Sonnet calls and 126 Gemini calls against 66 Sonnet calls. The Haiku cascade is right on 52 to 54 runs with 63 Sonnet calls and 126 Haiku calls, which is no better than the gate. On hand-crafted runs all costly policies reach 14 of 58. We could not price the cheap judges, so we compare calls. The cascade is an alternative that costs more calls and may buy a little accuracy; it does not need the rule score. Each cheap judge ran once, so there is no interval and no test.

\begin{table}[t]
\centering
\caption{Cascade baseline against the gate (exploratory; saved answers). Right is the number of runs with the exact step; Sonnet range is over the five runs. Cheap-judge calls are one per run.}
\label{tab:cascade}
\setlength{\tabcolsep}{3pt}
\begin{tabular}{@{}llccc@{}}
\toprule
Subset & Policy & Right & Sonnet calls & Cheap calls\\
\midrule
Algorithm (126) & Rules only & 27 & 0 & 0\\
 & Gate 0.8 & 54--56 & 66 & 0\\
 & Always ask & 58--61 & 126 & 0\\
 & Haiku alone & 47 & 0 & 126\\
 & Haiku, then Sonnet on disagreement & 52--54 & 63 & 126\\
 & Gemini alone & 49 & 0 & 126\\
 & Gemini, then Sonnet on disagreement & 56--59 & 90 & 126\\
\midrule
Hand-crafted (58) & Rules only & 11 & 0 & 0\\
 & Gate 0.8 & 14 & 5 & 0\\
 & Always ask & 14 & 58 & 0\\
 & Haiku, then Sonnet on disagreement & 14 & 7 & 58\\
 & Gemini, then Sonnet on disagreement & 14 & 17 & 58\\
\bottomrule
\end{tabular}
\end{table}

\subsubsection{Further analyses}
 A learned gate, call latency and tokens, variants of the engine's four multipliers, and a repeat of four settings with two Gemini judges are in Appendix~\ref{app:more}. With both Gemini judges the default gate beat the rules on the algorithm-generated runs (43 and 44 of 126 against 27), which is consistent with the pattern not being specific to the Claude judges.

\subsection{Reranking and voting}\label{sec:rerank}
Restricting the judge to the rules' top three costs 23.8 points, and voting buys under one point.
Restricting the judge to the rules' three best findings (S6) reaches 22.2\% [15.1, 30.2] on algorithm-generated runs against 46.0\% for asking on every run (S5): 13 runs favor S6 and 43 favor S5, a difference of $-23.8$ points [$-34.1$, $-12.7$], $p=7.3\times10^{-5}$ (Holm-adjusted $p=3.7\times10^{-4}$, C4).
The cause is a ceiling. The labeled step is among the rules' top three in only 33.3\% of algorithm-generated runs (42 of 126) and 31.0\% of hand-crafted runs (18 of 58), so S6 cannot exceed those values. Inside the ceiling, the judge picks the right one in 28 of 42 runs (67\%) and 14 of 18 (78\%). On hand-crafted runs S6 and S5 tie at 24.1\% (6 runs each way, $p=1$).
For RQ2 the answer on algorithm-generated runs is clear: restricting the judge to the rules' top three lowered step@1 by 23.8 points, and we advise against it with this rule engine, whose top three hold the labeled step in one run of three.

Voting over three and five always-ask runs (S7) gives 46.0\% and 46.8\% on algorithm-generated runs. Against S5 run 1, five votes fixed 2 runs and broke 1 ($+0.8$ points [$-1.6$, $+4.0$], $p=1$, C5), for four extra calls per run.
The five answers rarely differ. The top step is identical in all five runs on 114 of 126 algorithm-generated runs and 55 of 58 hand-crafted runs. Of the 126 algorithm-generated runs, 56 are right every time, 63 are never right and 7 are mixed. Voting can only change the mixed runs, so its possible gain is small.
For RQ3, voting did not pay for itself here: four extra calls per run bought 0.8 points [$-1.6$, $+4.0$].

\subsection{Transfer to \taub{}}\label{sec:tau}
The same policies were then run on \taub{}, where the judge behaved differently: never asking the judge is the most accurate policy, and the trust rule tuned on Who\&When did not transfer.
The main result below (the pre-set tests C1--C4 and C6 of Table~\ref{tab:evidence}, with Holm correction) is confirmatory; the rest of this section is exploratory. The rules-only step@1 on the \taub{} test set was 65\%, 68\% and 74\% across engine versions (Section~\ref{sec:setup}), so the test set was seen during engine development. The judge ran only on the final engine.
\begin{table}[t]
\centering
\caption{\taub{} test split (Claude 3.5 Sonnet trajectories). Step@ metrics on the 383 runs with a single reference step; category agreement on all 499. Labels are mechanical; checks of their quality are in the text. Rows S3--S8 use Sonnet 5.5.}
\label{tab:tau}
\footnotesize
\setlength{\tabcolsep}{1.5pt}
\begin{tabular}{@{}llccc@{}}
\toprule
ID & Policy & Step@1 (\%) & Step@3 (\%) & Category (\%)\\
\midrule
S1 & First write call & 74 & 74 & 29\\
S1 & Last write call & 55 & 55 & 29\\
S1 & Last model turn & 21 & 21 & 42\\
S1 & First tool error & 13 & 13 & 0\\
S0 & Rules only & 282/383=73.6 & 81 & 0\\
\midrule
S3 & Gate $\tau=0.8$ & 264/383=68.9 [64.2, 73.4] & 83.3 & 47\\
S5 & Always ask & 264/383=68.9 [64.2, 73.4] & 83.3 & 47\\
S2 & Judge alone & 239/383=62.4 [57.4, 67.1] & 62.4 & 52\\
S6 & Rerank top three & 264/383=68.9 [64.2, 73.4] & 81.5 & 2\\
S8 & Tuned rule$^{\dagger}$ & 265/383=69.2 [64.5, 73.6] & 83.3 & --\\
\bottomrule
\multicolumn{5}{@{}p{0.95\columnwidth}@{}}{\footnotesize $^{\dagger}$Chosen on Who\&When development data only, applied unchanged. Sonnet rows come from run 1 on the frozen commit (four more always-ask runs are reported below); category agreement for S8 was not scored.}
\end{tabular}
\end{table}

\subsubsection{Main result}
Table~\ref{tab:tau} shows the \taub{} test results. The rules' 73.6\% [69.2, 77.8] ties the first-write baseline because 378 of the 383 first guesses come from the point-of-no-return prior. The reference step is the first write call that deviates from the expected actions, and the rules' strongest prior is the first state-changing call, so label and prior largely coincide.
The gate opened on 487 of 499 runs, so S3 here behaves almost like S5.
In run 1, asking the Sonnet~5.5 judge (S3, identical to S5 on step@1: the two differ on no run) lowers step@1 from 73.6\% to 68.9\% [64.2, 73.4]: 26 runs fixed and 44 broken, $-4.7$ points [$-8.9$, $-0.5$] (C1, $p=0.041$, Holm-adjusted $p=0.17$). By our rule that is not a finding, but the direction is the opposite of Who\&When. Category agreement rises from 0\% to 47\%. The judge helps name the kind of mistake but moves the step away from a prior that is usually right.

Two cautions apply. The 383 runs cover 106 distinct tasks (up to 8 runs per task, median 3), so runs are not independent; a bootstrap that resamples tasks gives $-4.7$ points [$-10.7$, $+1.6$], which includes zero. And because label and prior largely coincide, the result shows the judge moving away from that prior, and it does not show that the rules localize well.

\subsubsection{Five always-ask runs (exploratory)}
Only one always-ask run on \taub{} existed when the main results were produced. We made four more on 30 November and 1 December 2026 with the same frozen code, model and prompts. They were not in the protocol, they are exploratory, and they are not in the Holm families. Table~\ref{tab:tau5} and Fig.~\ref{fig:tau}a show all five runs. The judge answered on 498 or 499 of the 499 runs in each. The rules alone are right on 282 of the 383 runs with a single reference step (73.6\%). The judge is below the rules in all five runs, by 0.5 to 4.7 points. The mean of the five runs is 70.2\%, which is $-3.4$ points from the rules [$-7.2$, $+0.1$], from a bootstrap over runs that ignores the grouping by task. The interval just includes zero. The sign agrees in all five runs, and the size varies by 4.2 points between runs, so the first run (a gap of 4.7 points) was at the high end. The \taub{} labels are still mechanical and unverified by a person.
\begin{table}[t]
\centering
\caption{Five always-ask runs on the 383 \taub{} test runs with a single reference step (exploratory). The rules alone are right on 282 (73.6\%). ``Fixed'' and ``broken'' count the runs the judge turns right or wrong relative to the rules; $p$ is the uncorrected exact McNemar test.}\label{tab:tau5}
\footnotesize\setlength{\tabcolsep}{4pt}
\begin{tabular}{@{}lcccccc@{}}
\toprule
Run & Correct & Step@1 (\%) & Fixed & Broken & Gap (points) & $p$\\
\midrule
1 & 264 & 68.9 & 26 & 44 & $-4.7$ & 0.041\\
2 & 270 & 70.5 & 28 & 40 & $-3.1$ & 0.18\\
3 & 266 & 69.5 & 24 & 40 & $-4.2$ & 0.060\\
4 & 280 & 73.1 & 30 & 32 & $-0.5$ & 0.90\\
5 & 264 & 68.9 & 25 & 43 & $-4.7$ & 0.038\\
\bottomrule
\end{tabular}
\end{table}

\subsubsection{Effect of the candidates}
Without the rules' candidates the judge is less accurate still. S2 reaches 62.4\% [57.4, 67.1], 6.5 points below S5 [+2.3, +11.0]; 48 runs favor S5 and 23 favor S2 (C3, Holm-adjusted $p=0.02$). So on \taub{} the candidates do help the judge, but never asking is still the most accurate on step@1. Only the judge names a category (45--52\% over all runs).
Reranking (S6) equals S5 on step@1 (42 runs each way, C4) and reduces category agreement to 2\%.

\subsubsection{The trust rule}
The trust rule did not transfer. Chosen on Who\&When development data, it trusts the judge when the rules' best score is below 0.7. On \taub{} test 378 of the 383 runs score below 0.7, so the rule trusts the judge almost everywhere and scores 69.2\% [64.5, 73.6], 4.4 points below the rules alone. Against the default gate it is 1 run better and 0 worse (265 runs against 264; C6). C6 uses the default gate here because no \taub{} development run existed when the protocol was set; on the later development run the best fixed setting is the rules alone.
The score does not separate the runs on \taub{}: it takes four values, and its area under the ROC curve for ``the judge fixes the rules'' is 0.340 (0.311 to 0.369 over the five runs; 0.5 is chance), so the cut-off does not select. On the 380 runs where the default gate opens, the rules are right on 74.2\% and the judge on 70.7\% (69.5\% to 73.7\%); on the 66 opened algorithm-generated runs they are right on 10.6\% and 53.3\% (51.5\% to 54.5\%). A gate pays only if the judge beats the rules on the runs it opens, a break-even condition that holds on Who\&When and fails here (exploratory). For RQ4, no: a trust rule tuned on Who\&When did not transfer (69.2\% against 73.6\% for the rules alone).
\subsubsection{Check of the labels (exploratory)}
\begin{figure}[t]
\centering
\includegraphics[width=\columnwidth]{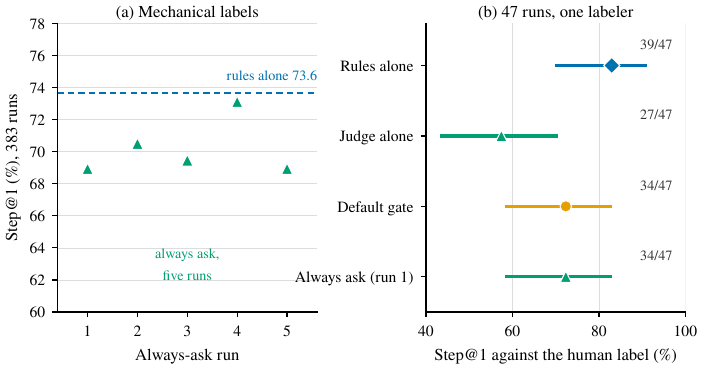}
\caption{(a) Step@1 on the 383 \taub{} test runs with a single reference step: the rules alone (dashed line) against the five always-ask runs. (b) Step@1 against one author's labels on a 47-run sample, with 95\% Wilson intervals; labels shown as correct runs out of 47 (exploratory).}
\label{fig:tau}
\end{figure}

One author labeled the first wrong step on a fixed random sample of 50 test runs (seed 7). The labeler did not see the reference label or any engine output, but did see the task's expected database changes. The labeler found an error in 47 runs and judged the agent correct in 3. No second person labeled the sample, so we have no human-to-human agreement. Of the 36 sampled runs that have a mechanical reference step, the human step equals it in 22 (61.1\%; 95\% interval 44.9 to 75.2), counting the 3 runs judged correct as disagreements. Those 3 all carry the mechanical category missing output, and the sample holds 4 such runs. The other 14 sampled runs have no mechanical step; the labeler gave a first-error step for all 14. Table~\ref{tab:human} scores the policies against the human step on the 47 runs with an error. The direction matches the main \taub{} result. The sample is small, the tests are uncorrected, and one labeler produced all labels (Fig.~\ref{fig:tau}b).
\begin{table}[t]
\centering
\caption{Policies against one author's labels on the 47 sampled \taub{} runs with an error (exploratory). The last three columns compare each policy with the rules alone (``only'' counts the runs where just one of the two is right); $p$ is the uncorrected exact McNemar test.}\label{tab:human}
\footnotesize\setlength{\tabcolsep}{3pt}
\begin{tabular}{@{}lcccccc@{}}
\toprule
Policy & Correct & \% & 95\% interval & Only rules right & Only policy right & $p$\\
\midrule
Rules alone & 39 & 83.0 & 69.9--91.1 & -- & -- & --\\
Judge alone (S2) & 27 & 57.4 & 43.3--70.5 & 14 & 2 & 0.004\\
Default gate (S3) & 34 & 72.3 & 58.2--83.1 & 7 & 2 & 0.18\\
Always ask, run 1 (S5) & 34 & 72.3 & 58.2--83.1 & 7 & 2 & 0.18\\
\bottomrule
\end{tabular}
\end{table}

\subsubsection{In-domain tuning (exploratory, post hoc)}
 We then ran the \taub{} development set (216 runs) and chose a rule on it from the same ten candidates. The judge lowers accuracy there too (rules only 73.6\%, a different run set that happens to round to the same figure as the test set; S3 63.0\%, S5 61.1\%, S2 53.2\%). The chosen rule trusts the judge only if its step is in the rules' top three: 76.4\% on development, 72.8\% [68.1, 77.0] on test, 0.8 points below the rules alone [$-2.6$, $+0.8$; $p=0.55$] and 3.9 above S3 and S5 [+0.0, +7.8; $p=0.067$]. All $p$ are uncorrected, the development set is small, and we chose this analysis after seeing the test results. In-domain tuning recovers most of the loss but does not beat never asking.

\subsubsection{Cost}
Always ask, judge alone and rerank each need 499 calls on the test split (the default gate 487), with 3.6 to 3.8 thousand input and 0.6 to 0.9 thousand output tokens per call. The development run added three settings (S2, S3, S5) of 298 failed runs each (216 with a single reference step); their answers came from 596 calls logged on 6 November: 298 for S5 (reused by S3 through the answer cache) and 298 for the judge-alone setting S2. Those calls used 1.54 million input and 0.43 million output tokens, about 7.4 USD at the list price of Table~\ref{tab:cost2}.

\subsection{A third benchmark: TraceElephant}\label{sec:te}
Both earlier benchmarks are small, and the judge helped on one and not on the other. We therefore ran the frozen setting once on a third benchmark.
The analysis plan (metric, tests, subsets, and what each outcome would let us claim) was fixed before the first judge call and is in the replication package. The rules, the threshold $\tau=0.8$ and the judge prompt were not changed.

\textbf{Data.} TraceElephant \citep{chen2026elephant} holds 220 failed runs of three agent systems with an annotated failure step: Captain-Agent and Magentic-One teams on GAIA and AssistantBench tasks, and SWE-Agent on SWE-bench.
Each logged step is one model call. We wrote a converter that turns a step into the spans our rules read, in the same way as for Who\&When: the model's reply, and one tool span per tool call, with the tool's result taken from the next step's input.
One run has no step label and is excluded, leaving 219. Without looking at labels, we set aside the 113 multi-agent runs whose task text also appears in a Who\&When run (first 90 characters, text match). They were used only to debug the converter and are not reported. The remaining 106 runs are the test set: 62 multi-agent and 44 SWE-Agent runs.

\textbf{Runs and statistics.} Sonnet~5.5 was asked on every test run, five times (530 calls, 4 December 2026), and the gate and the equal-budget policies were replayed from these answers as in Section~\ref{sec:added}. The replay matched the engine's own gate in all five runs (66 asks, identical predictions). One of the 530 answers could not be parsed; the rules' answer stands there.
Step@1 compares the top finding with the dataset's 1-based step id.
Intervals and tests are those of Section~\ref{sec:added}: one resample of the cases shared by the five judge runs, 10,000 resamples per seed, outer limits over seeds 1 to 5, and the exact McNemar test per run, uncorrected. This comparison is outside the six Holm-corrected tests.

\begin{table}[t]
\caption{Step@1 (\%) on the 106 TraceElephant test runs. Gate and always ask: mean of five judge runs, with the range over runs in parentheses. Rules alone give the same answer in every run. ``Asks'' is the number of runs on which the gate calls the judge.}\label{tab:te}
\centering\small
\begin{tabular}{lrrrcc}
\toprule
Set & Runs & Asks & Rules alone & Gate ($\tau=0.8$) & Always ask \\
\midrule
All & 106 & 66 & 8.5 & 24.9 (23.6--26.4) & 28.3 (26.4--30.2) \\
Multi-agent & 62 & 53 & 8.1 & 31.3 (29.0--33.9) & 31.3 (29.0--33.9) \\
SWE-Agent & 44 & 13 & 9.1 & 15.9 (15.9--15.9) & 24.1 (20.5--27.3) \\
\bottomrule
\end{tabular}
\end{table}

\begin{table}[t]
\caption{Paired differences in percentage points on the 106 TraceElephant test runs, with outer bootstrap limits over seeds 1--5 and the range of the exact McNemar $p$ over the five judge runs (uncorrected).}\label{tab:te-diff}
\centering\footnotesize\setlength{\tabcolsep}{3pt}
\begin{tabular}{lcccc}
\toprule
 & Gate $-$ rules & $p$ & Always ask $-$ gate & $p$ \\
\midrule
All (106) & +16.4 [+8.3, +24.7] & $<$0.0001--0.0009 & +3.4 [+0.8, +6.8] & 0.06--0.50 \\
Multi-agent (62) & +23.2 [+10.6, +36.1] & 0.0004--0.0044 & +0.0 [+0.0, +0.0] & 1.00 \\
SWE-Agent (44) & +6.8 [+0.0, +15.9] & 0.25 & +8.2 [+1.8, +15.9] & 0.06--0.50 \\
\bottomrule
\end{tabular}
\end{table}

\begin{figure}[t]
\centering
\begin{tikzpicture}
\begin{axis}[
  ybar, bar width=7pt, width=\columnwidth, height=5cm,
  ymin=0, ymax=46, ytick={0,10,20,30,40}, ylabel={Step@1 (\%)}, ylabel style={font=\footnotesize},
  symbolic x coords={All,Multi,SWE}, xtick=data,
  xticklabels={{All ($n=106$)},{Multi-agent ($n=62$)},{SWE-Agent ($n=44$)}},
  ticklabel style={font=\footnotesize}, enlarge x limits=0.3,
  nodes near coords, every node near coord/.append style={font=\scriptsize, rotate=90, anchor=west},
  legend style={font=\scriptsize, at={(0.5,1.03)}, anchor=south, legend columns=3, draw=none}]
\addplot[fill=gray!35, draw=gray] coordinates {(All,8.5) (Multi,8.1) (SWE,9.1)};
\addplot[fill=OIblue!60, draw=OIblue] coordinates {(All,24.9) (Multi,31.3) (SWE,15.9)};
\addplot[fill=OIamber!70, draw=OIamber] coordinates {(All,28.3) (Multi,31.3) (SWE,24.1)};
\legend{Rules alone, Gate, Always ask}
\end{axis}
\end{tikzpicture}
\caption{Step@1 on the TraceElephant test runs (mean of five judge runs). The gate asks on 66 of 106 runs: 53 of 62 multi-agent runs, where it equals always ask, and 13 of 44 SWE-Agent runs.}\label{fig:te}
\end{figure}
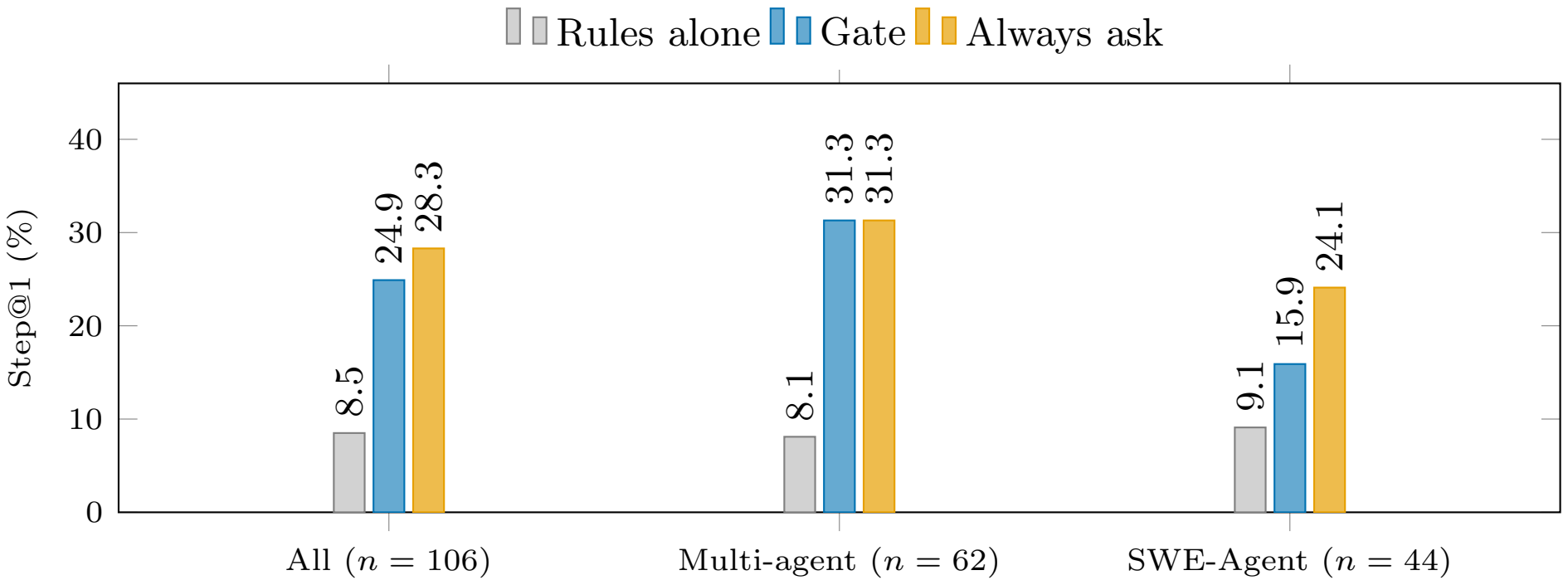

\textbf{Gate against rules.} Table~\ref{tab:te} gives step@1 for each policy, Table~\ref{tab:te-diff} the paired differences and Fig.~\ref{fig:te} the step@1 of the policies. On all 106 runs the gate beats the rules by +16.4 [+8.3, +24.7] points, and the interval excludes zero. On the 62 multi-agent runs the gain is +23.2 [+10.6, +36.1] points. On the 44 SWE-Agent runs it is +6.8 [+0.0, +15.9] points: the gate wins on 3 runs and loses on none in every judge run, and the interval reaches zero, so we cannot say the gate helps there.
The gate opens on only 13 of the 44 SWE-Agent runs, and asking always does better on them (+8.2 [+1.8, +15.9] points over the gate). On the multi-agent runs the gate opens on 53 of 62 runs and its answers equal those of always ask.

\textbf{Choosing the runs.} At the gate's own budget of 66 asks on all 106 runs, the gate scores 24.9 (23.6--26.4). Asking the shortest logs first scores 25.6 (25.0--25.9) by steps, a random choice 20.8 (19.7--22.0) and the longest logs first 14.7 (13.4--16.2). An oracle that asks only where the judge fixes a run scores 31.1 (29.2--32.1).
The gate is above a random choice and level with the free shortest-first rule, as on Who\&When. We find no evidence that the rule score selects runs better than log length does.

\textbf{Rule coverage.} The same four detector types fire on TraceElephant multi-agent runs as on Who\&When (hallucination, loops, run status, tool errors); SWE-Agent adds a fifth (point of no return). Rules alone are right on 8.5\% of the 106 runs, against 21.4\% on algorithm-generated Who\&When runs, so the rules are weaker here.

\textbf{What this shows.} The gain over the rules replicates on a third benchmark, for multi-agent runs and overall, but not measurably for SWE-Agent. Absolute accuracy is low: even asking always is right on 28.3\%. Most of the gain over the rules is the judge answering where the rules were almost always wrong, and on multi-agent runs the gate is close to always asking. The bootstrap resamples cases only, one judge model was used, and the rules read a converted view of logs they were not built for (Section~\ref{sec:threats}).

\section{Discussion}\label{sec:discussion}
\textbf{Main reading: cost and trust.}
The judge's help sits where logs are short and simple: 22 of the 27 extra correct runs on algorithm-generated logs come from the 45 shortest logs, and a free length rule matched Tracedown's score at the same budget (exploratory; Section~\ref{sec:added}). On \taub{} the rules alone were never beaten. The gate is therefore a cost decision to check on one's own logs, and we cannot say whether length or domain is the cause.

\textbf{Why the rules point too early.}
The walk-back stops at the earliest flagged step, and the strongest priors (first failed output, first state-changing call) are early by design. On the runs where the gate did not open, the rules' wrong verdicts are mostly too early: 37 of 40 on algorithm-generated runs and 30 of 43 on hand-crafted runs.

\textbf{Why one threshold may not fit all.}
The gate is a fixed cut on an uncalibrated score. On Who\&When and TraceElephant the judge helped, and on \taub{} it did not, but the \taub{} difference is not significant after correction and rests on mechanical labels (a 50-run check by one author points the same way, Section~\ref{sec:tau}). Domain, log length and the loop detector are confounded (Section~\ref{sec:added}), so the following reading is a hypothesis.
On algorithm-generated runs the cut separates easy from hard runs (33.3\% vs 10.6\%), which is why the judge's gain there is large.
On hand-crafted runs the loop detector's high scores keep the gate from opening (Section~\ref{sec:gate}) although the rules are no better above the cut than below it.
On \taub{} the opposite happens: scores are low, the gate is almost always open, and the judge overrides a prior that is right three times in four.
The break-even check makes this concrete: on the runs the gate opens, the judge beats the rules on algorithm-generated runs (53.3\% against 10.6\%) and not on \taub{} (70.7\% against 74.2\%), where the score takes four values and the gate opens on 380 of 383 runs.
A gate may therefore need to be set per domain on held-out data, or replaced by a learned trust rule; S8 tests the simplest version.

\textbf{Does a tuned trust rule help?}
On the Who\&When development halves S8 picked $s^\ast<0.7$, tied with the cut-offs 0.8 and 0.9, and on the test halves it was one run better than S3 on algorithm-generated runs (C6, $p=1$). The rules' scores are clustered, so any cut between 0.7 and 0.9 gives almost the same gate. It did not transfer to \taub{} (Section~\ref{sec:tau}). Re-tuning on \taub{} development data recovered most of the loss but did not beat the rules alone (exploratory).

\textbf{Practical guidance.}
On these data the default gate is a reasonable first setting to test on algorithm-generated runs: at 0.52 calls per run it recovers most of what asking always adds over the rules. Asking always adds four correct runs on run 1 (2.4 to 4.0 points across five replays) for 60 more calls, a gain that is not significant after correction. On hand-crafted runs the judge added nothing on the 53 runs the gate skipped, so the cheaper policy is as good there.
Neither restricting the judge to the rules' top three nor voting paid for its cost. On \taub{} the advice is different: the rules alone are most accurate on step@1, and the judge is useful only if a category is wanted. On our data, scoring the rules alone and the gate on a few labeled failures first would have shown the \taub{} loss before deployment. 

\textbf{A checklist before adopting a gate.} This is a recommendation, not a measured result. It follows from the \taub{} loss, and we did not test how many labeled failures are enough.
\begin{enumerate}
\item Collect a few labeled failures from your own system.
\item Score the rules alone, the gate, and asking always on them.
\item Check which runs the gate opens, and whether the judge fixes more runs than it breaks.
\item Keep the gate only if it beats the rules alone on your labels, at a call cost you accept.
\end{enumerate}

\section{Threats to Validity and Limitations}\label{sec:threats}
We group the threats by the question each one raises. Nothing below changes a number in Section~\ref{sec:results}; it limits what the numbers can support.

\textbf{Internal validity: did the design measure the policy?}
\begin{itemize}
\item \emph{Author bias}: we wrote the tool. The protocol, including all nine settings and six tests, was fixed before the new runs, and every setting is reported.
\item \emph{Post-hoc changes}: three engine fixes followed the first Who\&When scoring and all are listed. Fix (iii) corrects a general bug (sentences split at decimals and domains) but was committed after the first Who\&When scoring and raised hand-crafted step@1 from 10.3\% to 19.0\%, so the rules were adjusted after Who\&When results existed.
\item \emph{Hand-set constants}: the rule multipliers and caps (1.2, 0.8, 0.6, 0.7, 0.9, 0.99) were set by hand. Appendix~\ref{app:more} varies the four multipliers, not 0.9 or the 0.99 cap.
\item \emph{Non-determinism}: answers vary between calls; five S5 runs bound this on all three benchmarks, and the \taub{} runs differ by up to 4.2 points. The reported default gate is one run; Section~\ref{sec:added} replays it on the five always-ask runs, and those replays are not new API calls.
\item \emph{Overlap}: S7 includes S5 run 1.
\item \emph{Stale prompts}: the S3 answers predate later engine commits, but rebuilt prompts are identical (hash comparison).
\end{itemize}

\textbf{Construct validity: do the measures capture the idea?}
\begin{itemize}
\item \emph{Exact match}: we score exact step, which is stricter than the lenient rule of the original benchmark.
\item \emph{Label noise}: \taub{} labels are mechanical. A second AI agreed with them on 25 of 48 decided runs (52\%). One author, blind to the labels, agreed on the step in 22 of the 36 sampled runs that have a mechanical reference step (61\%). Only one person labeled, so we have no human-to-human agreement.
\item \emph{Label limit}: a benchmark study reports that at least 21\% of Who\&When instances cannot be reliably attributed from output-only logs \citep{chen2026elephant}, which may limit exact-step accuracy here.
\item \emph{Surface cues and contamination}: judges may exploit cues in the logs \citep{xu2026auditing}, and all three benchmarks are public, so the judges may have seen them (see the list of work not done below).
\item \emph{Compact transcript}: the judge reads a transcript cut at 120 steps, the same in every setting, not the full log. Algorithm-generated logs have 10 to 21 spans, so the cut never applies. 8 of 58 hand-crafted logs have 117 or more steps, and the gate asked on none. In the shortest third of algorithm-generated logs (a different split from Table~\ref{tab:length}) the gate asked on 38 of 42 and S3 is right on 27 against 7 for S0; the other thirds gain 4 and 3 runs (exploratory).
\end{itemize}

\textbf{External validity: do the results carry over?}
\begin{itemize}
\item \emph{Score level and cost}: the gate's gain rests on one score level (0.50) that overlaps with short logs (Section~\ref{sec:levels}), so we cannot say which explains it. The dollar figures are estimates at one list price with mean tokens per call, and the cheap judges of the cascade are not priced.
\item \emph{One engine}: all results come from one rule engine, which we wrote. We make no claim about other engines. We also looked at two other open engines without adding them to the study: AgentDebugX \citep{zhu2026agentdebugx} gave, as we ran it (package version 0.5.2), no confidence score that a gate could use, although its paper describes confidence values for ranked hypotheses, and the default ranker of AgentTrace \citep{wang2026agenttrace} always put the first step first. These were exploratory checks, we report no accuracy comparison, and they do not replace a second engine in the study.
\item \emph{Production use}: Who\&When and \taub{} give complete transcripts of failed runs. A deployed system must first capture such transcripts, and the call saving assumes that capture exists.
\item \emph{Model gap}: our judges are newer than the GPT-4o judges in \citet{zhang2025whowhen}. The main study uses one model family, and a second family (Gemini) was tried only in an exploratory run on Who\&When. S2 (judge alone, same model) is the fair comparison, and published numbers are context only. Stronger published methods exist (Section~\ref{sec:related}); we make no claim of state-of-the-art attribution, only about when to consult a judge.
\item \emph{Three benchmarks}: the contrast between domains rests on Who\&When, \taub{} and TraceElephant. \taub{} has noisy labels and a test set seen during engine development. TraceElephant uses the same systems and similar task sources as Who\&When (the 62 multi-agent test runs avoid Who\&When tasks only by a text match), its step labels were first annotated with a Krippendorff's alpha of 0.64 \citep{chen2026elephant}, and the rules read a converted view of its logs that they were not built for. Only 106 runs were scored, with one judge model, and the SWE-Agent result (44 runs) is inconclusive.
\end{itemize}

\textbf{Conclusion validity: do the statistics support the claims?}
\begin{itemize}
\item \emph{Sample size}: 126 and 58 runs give wide intervals; we test only on algorithm-generated runs and \taub{} and report hand-crafted results as estimates.
\item \emph{Independence}: the 383 \taub{} runs cover only 106 tasks, so we also report a task-clustered interval.
\item \emph{Resampling}: the bootstrap intervals of the added analyses resample cases and not judge runs. The five judge runs are samples from one model, so judge-side variation is averaged, not propagated.
\item \emph{Multiple tests}: six tests with Holm correction; the Haiku analyses and the added analyses of Section~\ref{sec:added} are exploratory and uncorrected.
\end{itemize}

\textbf{Work not done.}
We did not:
\begin{itemize}
\item run a second rule engine, or another hybrid method such as AgentDebugX under the same gate (it exposes no score to gate on);
\item run the Gemini judges on \taub{}, or more than once per setting except for always ask (twice);
\item run a second judge model on TraceElephant, a cascade that asks a cheaper judge first, or an escalation rule based on disagreement between sampled answers;
\item verify all \taub{} labels by hand, or have a second person label the 50-run sample;
\item run a contamination test or a surface-cue test;
\item compute a dollar cost per diagnosis;
\item make a fresh S3 run with new API calls (the replays in Section~\ref{sec:added} reuse the always-ask answers);
\item separate domain from log length, which are confounded in these data.
\end{itemize}

\section{Conclusion}\label{sec:conclusion}
Whether a hybrid attribution tool should consult its judge is a policy decision that changes both cost and, in some settings, accuracy. Across three benchmarks the effect differed, and we cannot separate domain from log length.
On our data the judge's help is concentrated in short, simple logs and at one rule score (0.50), and the two overlap. A free length rule matched Tracedown's score at the same call budget and beat it at smaller budgets (exploratory).
We find four things.
First, on algorithm-generated Who\&When runs the gain from a Sonnet~5.5 judge lies in the 66 runs the gate sent to it, at 0.52 calls per run (21.4\% to 42.9\%). Asking on every run adds 2.4 to 4.0 points over the gate across five replays, at 1.9 times the calls, a gain that is not established after correction.
Second, restricting the judge to the rules' top three costs 23.8 points; voting and the tuned trust rule change nothing measurably.
Third, on \taub{} the rules alone are most accurate on step (73.6\%), and the judge gives 68.9\% to 73.1\% over five runs, never above the rules (the first run is not significant after correction).
Fourth, a frozen-setting check on 106 TraceElephant runs found a gain over the rules of +16.4 [+8.3, +24.7] points (8.5\% to 24.9\%), clear on its 62 multi-agent runs and not measurable on its 44 SWE-Agent runs, where the gate opened on 13 runs.
So the judge's gain sits where the rules are weak, which on these data largely means short logs (RQ1); top-three restriction lowers accuracy (RQ2); voting does not pay (RQ3); and the tuned rule did not transfer (RQ4).
These results rest on 126 algorithm-generated and 58 hand-crafted runs from two systems, 106 TraceElephant runs from three systems, on two Claude judges (a Gemini check on Who\&When is exploratory), and on mechanically derived \taub{} labels (checked by one author on 50 runs). They show when a judge helped on these data and do not show that the effect holds elsewhere. A simple learned gate did not beat the fixed gate (exploratory, Appendix~\ref{app:more}).
Next steps are a gate learned or calibrated per domain from a few labeled failures, human-verified \taub{} labels, and replay of runs from the blamed step to check fixes, which static benchmarks cannot support.

\section*{Data Availability}
Tracedown is open source (Apache-2.0) at \url{https://github.com/nbn07/agent-tracedown}. The replication package (version 4, \url{https://doi.org/10.5281/zenodo.24850941}, which replaces version 3 (\url{https://doi.org/10.5281/zenodo.24850770}, whose cost analysis used a wrong token source); version 1 is \url{https://doi.org/10.5281/zenodo.24059407}) contains the frozen code (commit \texttt{00550a9}), the Who\&When split file, every judge answer (including the Gemini runs and the five \taub{} and five TraceElephant always-ask runs), per-run outcome files, call logs, the analysis, replay, engine-variant, second-judge and learned-gate scripts with their results files, the score-level, dollar-cost and cascade analyses of Section~\ref{sec:levels}, and the literature-search and citation-check records. The nine settings are listed in the how-to page \texttt{PAPER-A.md}. The separate protocol document in which the settings, splits and six tests were fixed on 4 November 2026 is not in the package, so that the six tests were pre-set rests on the authors' account and the dated code commit. Most tables can be recomputed from saved answers without API calls, but we re-ran only the new analysis script from the extracted package; the other scripts read converted benchmark logs that are not shipped, and the inputs of the 50-run human check are withheld until the second labeler has finished, so that table cannot be recomputed from the package. The TraceElephant check adds the converter and its tests, the analysis plan fixed before the first judge call, the dev/test split file, the 530 judge answers with call logs and the analysis script with its output; the TraceElephant logs and their converted form are not redistributed; the converter regenerates them from the public release, and a content hash that ignores random trace identifiers lets a reader check the regenerated file.

\section*{Statements and Declarations}
\noindent\textbf{Funding.} No funding was received for this work.\par
\noindent\textbf{Competing interests.} The authors developed Tracedown, the open-source tool (Apache-2.0) used as the instrument in this study. The authors declare no competing interests.\par
\noindent\textbf{Author contributions.} Naveen Babu Narayanan Nair: Conceptualization, Methodology, Software, Investigation, Data curation, Visualization, Writing -- original draft, Writing -- review \& editing. Navanith Naveen Babu Nair: Validation, Formal analysis, Review.\par
\noindent\textbf{ORCID.} Naveen Babu Narayanan Nair: \url{https://orcid.org/0009-0001-1425-498X}. Navanith Naveen Babu Nair: \url{https://orcid.org/0009-0007-4276-4040}.\par
\noindent\textbf{Use of AI tools.} The authors used Claude (Anthropic) to assist in drafting and revising the manuscript text and in writing analysis scripts. The study design, the experiments, the choice of analyses and the interpretation of results are the authors' own. AI models were also part of the experiments: Claude Sonnet~5.5 and Haiku~5.5 as judges, Gemini~3.5 Flash-Lite and Gemini~3.8 Flash (Google) as judges in a second-family check, and Microsoft Copilot as a second labeler of 50 \taub{} runs (Section~\ref{sec:setup}). Gemini and Copilot were not used to write the manuscript or the scripts, and no other AI tool was used for either. The authors reviewed, verified, and edited all content and take full responsibility for it.
\section*{Acknowledgment}
The use of an AI assistant is described in Section~\ref{sec:ai} and under Statements and Declarations.

\begin{appendices}
\section{Further exploratory analyses}\label{app:more}
The analyses in this appendix were run after the main results were seen. They are not among the six tests or the Holm families.
\subsection{Gate signal and headroom}\label{sec:signal}
These analyses reuse the saved answers and are not among the six tests. They were run after the main results were seen.

\par\smallskip\noindent\textbf{Signal.} On algorithm-generated runs the rules' score $s^\ast$ is a weak guide to whether the rules are right (area under the ROC curve, AUC, 0.636 [0.505, 0.758]; 0.5 means no signal). On hand-crafted runs it gives none (0.463 [0.268, 0.649]). The signal comes from the 40 runs with $s^\ast=0.5$, where the rules are never right and the judge is right in 25 (run 1; 25 to 27 over five runs). Among the 56 runs at $s^\ast=0.9$ the score cannot rank runs.

\par\smallskip\noindent\textbf{Headroom.} An oracle that asks the judge exactly when it helps would reach 50.0--52.4\% over the five always-ask runs, against 42.9\% for the default gate and 46.0--48.4\% for asking always. A better gate could therefore add about 7 to 10 points over the default gate on algorithm-generated runs. On hand-crafted runs the oracle (24.1\%) equals the default gate, so there is no headroom.

\par\smallskip\noindent\textbf{Random gate.} A random gate that asks the judge on the same 66 of 126 runs would average 34.3\% (95\% of 20,000 random draws fall between 30.2\% and 38.9\%, using the always-ask answers of run 1), against 42.9\% for the default gate. So the gate's choice of runs carries information, but the length analysis in Section~\ref{sec:added} suggests that most of that information is log length. On hand-crafted runs a random gate asking on 5 of 58 would average 19.4\%, against 24.1\%.

\par\smallskip\noindent\textbf{Who wins when they disagree.} When the rules score at least 0.8 and the judge is asked anyway (S5, run 1), the judge answered on 58 of the 60 algorithm-generated runs where the gate did not open. It names a different step from the rules' top finding in 32 of those 58 and in 40 of 53 hand-crafted runs. The verdict carries the judge's step in only 31 of the 58 and 15 of the 53; below 0.8 it always does (66 of 66 and 5 of 5).

\par\smallskip\noindent\textbf{Pooled runs.} Pooling the five always-ask runs gives +4.3 points over the single default-gate run [+1.0, +8.3] (uncorrected sign-flip test, $p=0.023$). This compares five always-ask runs with the single reported gate run. When the gate is rebuilt from each always-ask run, the gap is smaller (2.4 to 4.0 points; Section~\ref{sec:added}).

\par\smallskip\noindent\textbf{Both Who\&When subsets together.} Over all 184 runs the rules are right on 38 (20.7\%). The default gate, rebuilt from each of the five always-ask runs, is right on 68 to 70 (37.0\% to 38.0\%), against 72 to 75 (39.1\% to 40.8\%) for asking always. The gate fixes 35 to 37 runs and breaks 5 (exact McNemar $p$ from $4.4\times10^{-7}$ to $1.4\times10^{-6}$, uncorrected). The mean gain over the rules is $+17.0$ points; the bootstrap limits over seeds 1 to 5 are $+10.7$ to $+23.5$ (one resample of the cases shared by the five judge runs).

\par\smallskip\noindent\textbf{Threshold sweep.} We replayed the gate at every score level (saved answers; Table~\ref{tab:budget} gives other budgets). On algorithm-generated runs any threshold above 0.5 up to 0.9 opens the gate on 60 to 66 runs and gives 43.8\% to 44.6\%; on these runs $\tau=0.9$ gives the same gate as 0.8, because no run scores between 0.8 and 0.9. A threshold above 0.9 opens it on 122 runs and gives 47.1\%. On hand-crafted runs thresholds above 0.5 up to 0.8 open 4 or 5 of 58 runs, and every threshold above 0.5, up to asking always, gives 24.1\%. On \taub{} the gate is shut below 0.55, opens on 198 runs for a threshold from 0.6 to 0.66 (66.1\%), and on 378 to 383 runs for any threshold above 0.66 (70.2\% to 70.4\%). The constant 0.8 was set before any judge result existed; this sweep shows how little it matters on Who\&When and that no threshold above 0.55 beat the rules alone on \taub{}.

\par\smallskip\noindent\textbf{Judge confidence.} The judge reports a confidence between 0 and 1 with each answer, and we use that number as given. It is a weak guide to whether the judge's step is right: the area under the ROC curve is 0.605 on algorithm-generated runs (0.573 to 0.647 over the five always-ask runs), 0.490 (0.447 to 0.536) on hand-crafted runs and 0.544 (0.512 to 0.565) on \taub{}. The expected calibration error (answers pooled over the five runs, bins 0.1 wide from 0.5 with one bin below) is 0.043, 0.154 and 0.263. On algorithm-generated runs step accuracy rises from 37.4\% for confidence below 0.5 (211 answers) to 61.0\% and 60.0\% for 0.7 to 0.9 (66 answers); on \taub{} it is 68.6\% below 0.5 (1,088 answers) and 80.3\% and 87.0\% for 0.6 to 0.8 (297 answers). A rule that trusts the judge when it says it is confident therefore has little to work with, and neither tuning run of S8 chose a rule based on it.

\subsection{Learned gate, latency and engine variants}
\par\smallskip\noindent\textbf{A learned gate.} We tried a simple learned gate on all 184 runs. For each run, a linear regression fitted on the other 183 runs (leave-one-out) predicts the judge's benefit from features, and the gate asks on the 71 runs with the highest predicted benefit, the same call budget as the default gate. This is a linear regression on the benefit, not a tuned classifier. Rules only get 38 runs right, the default gate 68, asking always (run 1) 72 and the oracle 77. The learned gate gets 68 right with $s^\ast$ alone, 68 with $s^\ast$ and log length, and 69 with $s^\ast$, log length and subset. A simple learned gate therefore did not beat the fixed 0.8 gate at the same budget (68 to 69 against 68). A more careful learned gate might do better, and we did not test one.

\par\smallskip\noindent\textbf{Latency and tokens per call.} The call logs of the Who\&When runs hold per-call figures. For Sonnet 5.5 (736 calls, always-ask runs 2 to 5) latency has a median of 5.0 s, a 95th percentile of 7.1 s and a maximum of 12.5 s, and the median call uses 2,719 input and 495 output tokens. For Haiku 5.5 (113 calls) the median latency is 3.9 s, the 95th percentile 6.1 s and the maximum 8.3 s, with 3,119 input and 701 output tokens at the median. The Haiku figures come from its 113 logged calls, which we did not separate by setting. Dollar estimates are in Table~\ref{tab:cost2}.

\par\smallskip\noindent\textbf{Engine variants.} To test whether the results depend on the four hand-set multipliers of the rule engine (boost for root causes 1.2, unused output 0.6, symptom 0.8, wording after an action 0.7), we rebuilt the engine in a scratch copy with each multiplier at three values (1.0, 1.2, 1.4; 0.4, 0.6, 0.8; 0.6, 0.8, 1.0; 0.5, 0.7, 0.9). This gives 81 variants, and the default engine is one of them. We replayed the default gate over saved judge answers. Two sets of answers were used. Set A is the second always-ask run, made with the default engine's candidate list in the prompt. Set B is the judge-alone run, made without any candidate list, so it does not depend on the engine. On algorithm-generated runs the rules alone were right on 27 of 126 in every variant. The default gate opened on 64 to 66 runs and was right on 55 to 57 (43.7\% to 45.2\%), a gain of 28 to 30 runs over the rules. Asking always exceeded the gate by 0 to 5 runs. On hand-crafted runs the rules alone were right on 11 to 16 of 58 (19.0\% to 27.6\%), depending on the variant. The gate opened on 5 or 6 runs and added 2 or 3. The judge's gain is therefore stable across these variants, but the rules-only level on hand-crafted runs is not: it reaches 20.7\% (12 of 58) when the root-cause boost alone is removed and 27.6\% (16 of 58) in the most favourable variant. We did not choose among variants. This varies four multipliers of one implementation. It does not vary the detectors' base confidences, the 0.99 cap or the structure of the engine, and it is not a second engine.
\par\smallskip\noindent\textbf{A second judge family (exploratory).} To test whether the pattern depends on the Claude judges, we repeated four settings on Who\&When with two Google models, Gemini~3.5 Flash-Lite and Gemini~3.8 Flash, through an OpenAI-compatible interface with temperature 0 (the Claude judges use the API default or temperature 0, see Section~\ref{sec:setup}). The engine, prompts and frozen code are unchanged. The settings are always ask (two runs), judge alone and rerank top three. The default gate was rebuilt from always ask run 1 and run 2, as above. We did not run Gemini on \taub{}, and we did not run the correct-answer setting. The judge answered on 125 or 126 of the 126 algorithm-generated runs in every pass and on all 58 hand-crafted runs. Counts are out of all runs. Table~\ref{tab:gemini} gives the counts for run 1.

\begin{table}[t]
\centering
\caption{Second judge family on Who\&When (exploratory, added after the main results). Runs with the exact step; the gate and always ask are run 1. Sonnet 5.5 is repeated from Table~\ref{tab:whowhen}.}\label{tab:gemini}
\setlength{\tabcolsep}{3pt}
\footnotesize
\begin{tabular}{@{}lcccc@{}}
\toprule
Setting & Rules only & Sonnet 5.5 & Flash-Lite & 3.8 Flash\\
\midrule
\multicolumn{5}{@{}l}{\emph{Algorithm-generated ($n=126$)}}\\
Default gate & 27 & 54 & 43 & 44\\
Always ask & 27 & 58 & 50 & 44\\
Judge alone & 27 & 59 & 47 & 44\\
Rerank top three & 27 & 28 & 28 & 31\\
\multicolumn{5}{@{}l}{\emph{Hand-crafted ($n=58$)}}\\
Default gate & 11 & 14 & 12 & 11\\
Always ask & 11 & 14 & 13 & 11\\
Judge alone & 11 & 12 & 10 & 9\\
Rerank top three & 11 & 14 & 13 & 16\\
\bottomrule
\end{tabular}
\end{table}

On algorithm-generated runs both Gemini models improve on the rules with the default gate: 43 of 126 (34.1\%) for Flash-Lite in both runs and 44 of 126 (34.9\%) for 3.8 Flash in both runs, against 27 of 126 (21.4\%) for the rules. The gate fixes 19 to 20 runs and breaks 3 to 4 for Flash-Lite, and fixes 22 to 23 and breaks 5 to 6 for 3.8 Flash (exact McNemar $p$ between 0.0009 and 0.0023 across the four comparisons, uncorrected). The gain is smaller than with Sonnet (42.9\% to 44.4\% over five runs). Reranking the top three candidates hurts for both models (22.2\% and 24.6\%), as it does for Sonnet (22.2\%). The comparison of always ask with the gate depends on the model. For Flash-Lite, asking always is right on 6 to 7 runs more than the gate (39.7\% and 38.9\% against 34.1\%). For 3.8 Flash the difference is 0 and $-2$ runs. On hand-crafted runs (58) the differences are small: the rules are right on 11, the gate on 11 or 12 and always ask on 11 or 13, for both models. Judge alone is right on 10 (Flash-Lite) and 9 (3.8 Flash) against 11 for the rules, and reranking adds 2 and 5 runs. These are single comparisons on 58 runs and we draw no conclusion from them. Each model was run once per setting apart from always ask, so judge sampling noise is covered only for that setting. Two model families, both reached through one interface, are still a small sample of judges.

\end{appendices}

\bibliography{refs}

\end{document}